# Ocean boundary forecasts enhance hybrid dynamical–AI seasonal prediction

Yanbo Nie*[1], Agniv Sengupta[1], Duncan Watson-Parris[2], Michael J. DeFlorio[1], and Luca Delle Monache[1]

[1] Center for Western Weather and Water Extremes, Scripps Institution of Oceanography, University of California San Diego, La Jolla, CA, USA

[2] Scripps Institution of Oceanography and Halıcıoğlu Data Science Institute, University of California San Diego, La Jolla, CA, USA

Corresponding author: Yanbo Nie (yanie@ucsd.edu)

## Abstract

Seasonal precipitation prediction is essential for climate-risk preparedness but remains challenging, motivating the exploration of the potential of hybrid dynamical–artificial intelligence (AI) atmospheric models with forecast-evolving boundary conditions. We drive NeuralGCM with forecasted sea surface temperature and sea ice anomalies superimposed on climatology from reanalysis, and evaluate its hindcasts against a simplified forcing configuration with persistence and a dynamical prediction system, SEAS5, that provides the boundary conditions. Evolving forcing improves circulation and precipitation skill relative to persistence. Although performing broadly comparably in accuracy and better in uncertainty calibration, comparisons with SEAS5 vary across regions. NeuralGCM shows locally higher precipitation skill than SEAS5 over the western United States in winter and the Tibetan Plateau region in summer. Exploratory diagnostics associate these gains with jet-related variability, background-flow biases, and barotropic energy conversion. These findings highlight forecast-evolving boundaries and realistic atmospheric circulation responses as complementary key factors for hybrid seasonal prediction.

# Introduction

Seasonal prediction provides climate information at lead times relevant to water management, agriculture, energy planning, disaster preparedness, and public health. As atmospheric initial-condition information decays, predictability increasingly depends on slowly evolving components of the Earth system, particularly the ocean, land surface, and cryosphere[1,2]. These components influence atmospheric circulation and provide sources of predictability associated with phenomena such as the El Niño–Southern Oscillation (ENSO). Operational systems therefore use coupled atmosphere–ocean–land–sea-ice models to predict climate over the coming months. The European Centre for Medium-Range Weather Forecasts (ECMWF) fifth-generation seasonal forecasting system, SEAS5, is a prominent example, with substantial skill in predicting ENSO and associated large-scale atmospheric variability[3]. Nevertheless, seasonal precipitation prediction remains challenging in the extratropics [4-6]. In California, for example, winter precipitation is strongly influenced by a relatively small number of atmospheric rivers, whose landfall and resulting precipitation depend on North Pacific circulation and the position and strength of the jet stream[7-10]. Improving regional precipitation prediction therefore requires both useful boundary-condition forecasts and a realistic atmospheric response to them.

Artificial intelligence (AI)-based models offer new pathways for atmospheric prediction. Models such as Pangu-Weather and GraphCast have achieved medium-range deterministic forecast skill comparable to or exceeding that of leading numerical systems at substantially lower inference cost [11,12], while generative models such as GenCast extend these advances to probabilistic forecasting[13]. Seasonal prediction poses additional requirements, including stable autoregressive integrations and realistic low-frequency variability and responses to evolving boundary conditions[14]. Ai2 Climate Emulator version 2 (ACE2), for example, supports long integrations with prescribed sea surface temperature (SST) and $CO_2$ forcing[15]. Hybrid dynamical–AI models provide another promising alternative. For example, NeuralGCM combines a differentiable dynamical core for resolved atmospheric dynamics with neural-network parameterizations of unresolved processes[16]. It produces competitive deterministic and ensemble weather forecasts and supports multidecadal atmosphere-only simulations with prescribed SST and sea ice concentration (SIC). These capabilities motivate evaluating whether hybrid or AI atmospheric models can translate predicted boundary variability into useful seasonal circulation and precipitation forecasts.

Recent studies have begun to assess this potential. ACE2 produces skillful winter predictions when initial SST and sea-ice anomalies are persisted on their climatological annual cycles[17]. A similar configuration of NeuralGCM generates realistic large-scale atmospheric variability and useful predictions of tropical cyclone activity[18]. GenCast experiments also reproduce important aspects of the atmospheric response to ENSO using persisted SST anomalies and assess sensitivity to observed SST forcing[19]. These studies demonstrate seasonal prediction capabilities beyond the models’ short-range training horizons, but persistence omits subsequent boundary-anomaly evolution. The sensitivity of atmospheric seasonal predictions to SST forcing is well established in traditional two-tier forecasting, including the errors introduced by persisting SST anomalies[20]. The question for AI or hybrid prediction is therefore how much evolving boundary forecasts improve an existing persistence-based configuration, and how the resulting circulation and precipitation skill compares with that of the coupled dynamical system providing those forecasts. Regional diagnostics are also needed to assess how differences in atmospheric variability and background flow relate to precipitation skill.

Here, we present a forecast-forced configuration of NeuralGCM (NGCM-FF) in which SST and SIC anomalies evolve according to SEAS5 ensemble forecasts and are added to an ERA5 climatology (Fig. 1; see Methods). We compare hindcasts initialized on 1 November and 1

May during 1981–2024 with NeuralGCM driven by persisted initial boundary anomalies (NGCM-PF) and with SEAS5, evaluating the subsequent December–February (DJF) and June–August (JJA) seasonal means. The comparison with NGCM-PF assesses the value of the forecast-forced configuration within the same atmospheric model, while the comparison with SEAS5 evaluates its performance relative to the coupled system supplying the boundary anomalies. We then examine winter precipitation over the United States and summer precipitation over the Tibetan Plateau and surrounding regions to investigate the mechanisms behind regional skill differences. Together, these analyses demonstrate the practical value of forecast-evolving boundaries for skillful hybrid seasonal prediction.

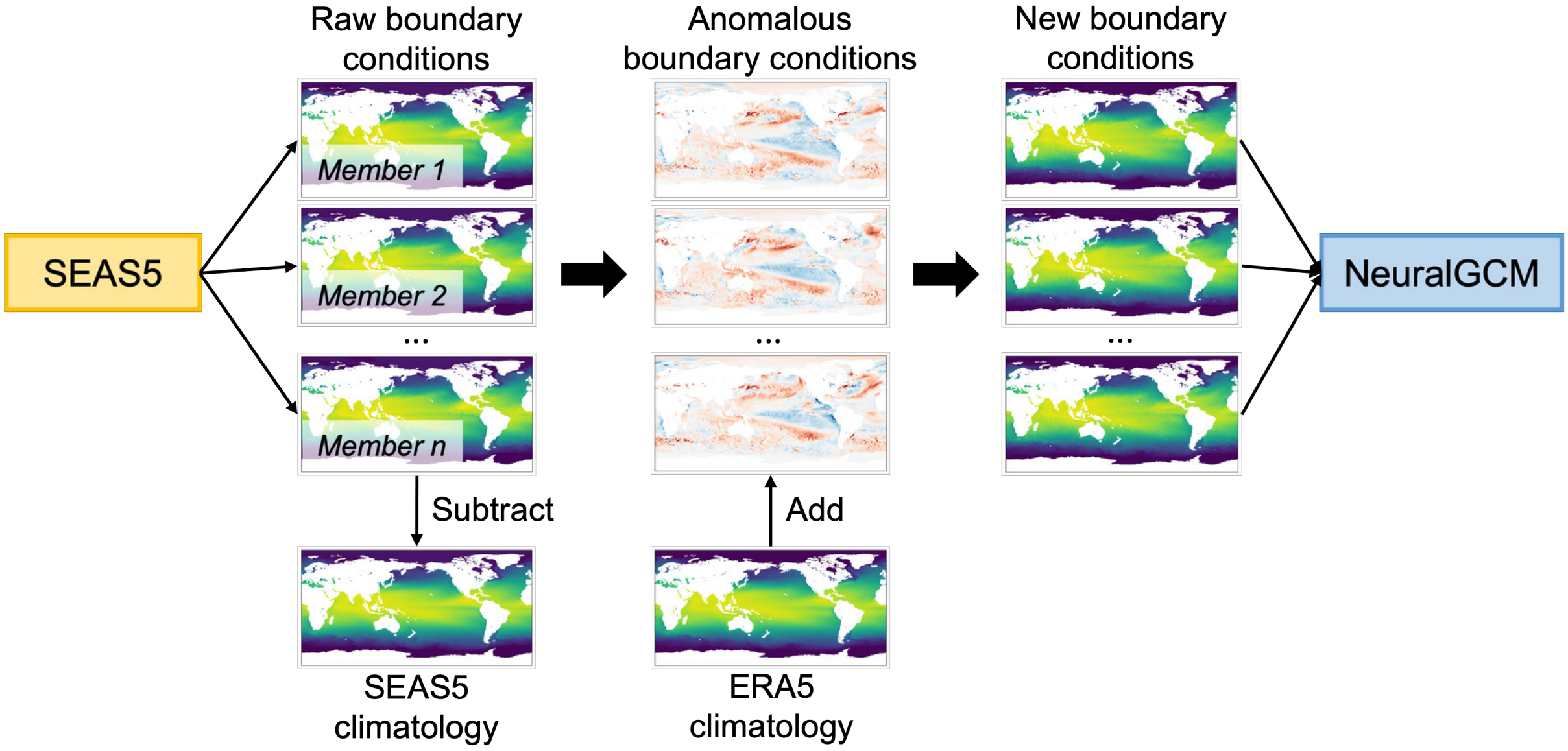

**Fig. 1. Schematic demonstrating the NGCM-FF ensemble generation workflow.** The anomalies of boundary conditions, including sea surface temperature and sea ice concentration, are first extracted by subtracting the daily climatology calculated as the multi-year 25-member mean of SEAS5 forecasts. The calendar-day ERA5 climatology of boundary conditions is then added to the obtained anomalies to recreate new boundary conditions to drive the NeuralGCM model.

# Results

## Predictive skill for atmospheric circulations

We first evaluated temporal correlation coefficients (TCCs) regarding the ensemble mean of anomalies for six representative atmospheric variables: 200-hPa zonal and meridional winds (U200 and V200), 500-hPa geopotential height (Z500), 700-hPa specific humidity (Q700), and 850-hPa zonal and meridional winds (U850 and V850). For DJF forecasts, NGCM-FF exhibits skillful prediction over most areas globally, particularly over the tropics and midlatitude oceans (Figs. 2a-f). NGCM-FF significantly outperforms NGCM-PF over many regions, with the gains mainly from the tropics and midlatitudes (Figs. 2g-l). These gains can be considered the advantage of SEAS5-forecasted boundary forcings over forcings with persistent initial anomalies. NGCM-FF demonstrates overall skill comparable to SEAS5, with no significant differences in TCC between the two systems across most regions and variables (Figs. 2m-r). Nevertheless, we notice that NGCM-FF outperforms SEAS5 regarding U200 and Z500 over the North Pacific (Figs. 2m, o), while underperforming SEAS5 over the tropics (Fig. 2o; Z500).

Evaluating detrended circulation fields yields similar skill patterns (Fig. S1), indicating that the degradation in Z500 forecast skill primarily reflects errors in interannual variability. The results for the JJA season resemble those of DJF, while the overall skill is slightly lower (Fig. S2–3).

We further evaluate the root mean square error (RMSE) for ensemble means calculated across initialization, latitude, and longitude for the whole globe, tropics (25°S–25°N), northern extratropics (25°–90°N), and southern extratropics (25°–90°S), focusing on zonal and meridional winds, geopotential height, specific humidity, and temperature at five pressure levels: 200, 500, 700, 850, and 1000 hPa. NGCM-FF is superior to NGCM-PF for almost all variables and levels, with only a few exceptions: zonal wind at 850–700 hPa over the northern extratropics and meridional wind at 850–500 hPa over both extratropics (Figs. S4a-d; S5a-d). Comparing NGCM-FF with SEAS5, during the DJF season, NGCM-FF exhibits lower errors in winds across most vertical levels and T850 globally and in the northern and southern extratropics, though it shows higher errors for most other variables (Figs. S4e-h); however, during the JJA season, NGCM-FF loses its advantage regarding the global wind field and T850 while retaining its advantage in the wind field over the northern extratropics (Figs. S5e-h).

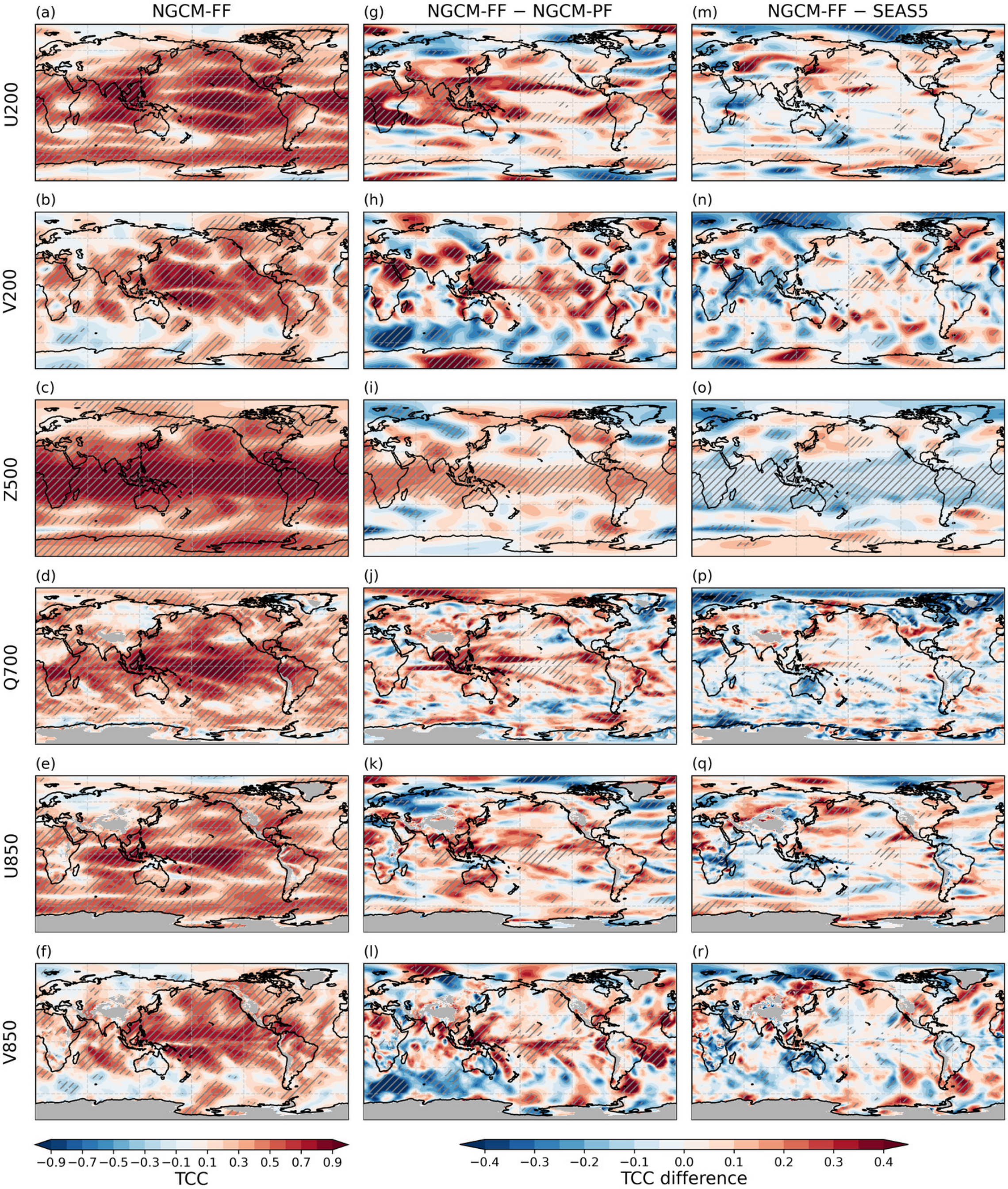

**Fig. 2. Correlation skill for boreal winter (DJF) atmospheric circulation anomalies.** Temporal correlation coefficients (TCC) between the ensemble mean of predicted DJF seasonal anomalies from NGCM-FF and ERA5 for **a** U200, **b** V200, **c** Z500, **d** Q700, **e** U850, and **f** V850 during 1981–2024. **g-l** As in a-f, but for the difference in TCC between NGCM-FF and NGCM-PF. **m-r** As in g-l, but between NGCM-FF and SEAS5. Hatched areas are significant at the 90% confidence level. Gray shading masks regions where the pressure level is below the surface.

## Predictive skill for precipitation

We next evaluate predictive skills for precipitation. NGCM-FF exhibits substantial skill in predicting seasonal-mean precipitation anomalies, with the highest TCCs concentrated across the tropical Indo-Pacific and extending into other parts of the tropical belt and extratropical oceans in both DJF and JJA (Figs. 3a, b). Relative to NGCM-PF, NGCM-FF shows widespread TCC improvements, particularly over the Indian Ocean, Maritime Continent, and tropical Pacific, with the enhancement generally more spatially extensive in JJA (Figs. 3c, d). This indicates that incorporating evolving SST and SIC anomalies substantially improves tropical precipitation prediction compared with simplified boundary forcing. As expected, the differences between NGCM-FF and SEAS5 are smaller and more spatially heterogeneous, comprising interspersed regions of positive and negative differences with relatively limited areas of statistical significance (Figs. 3e, f). The results for ranked probability skill score (RPSS) resemble those for TCC (Fig. S6). Thus, NGCM-FF performs broadly comparably to SEAS5 at the global scale.

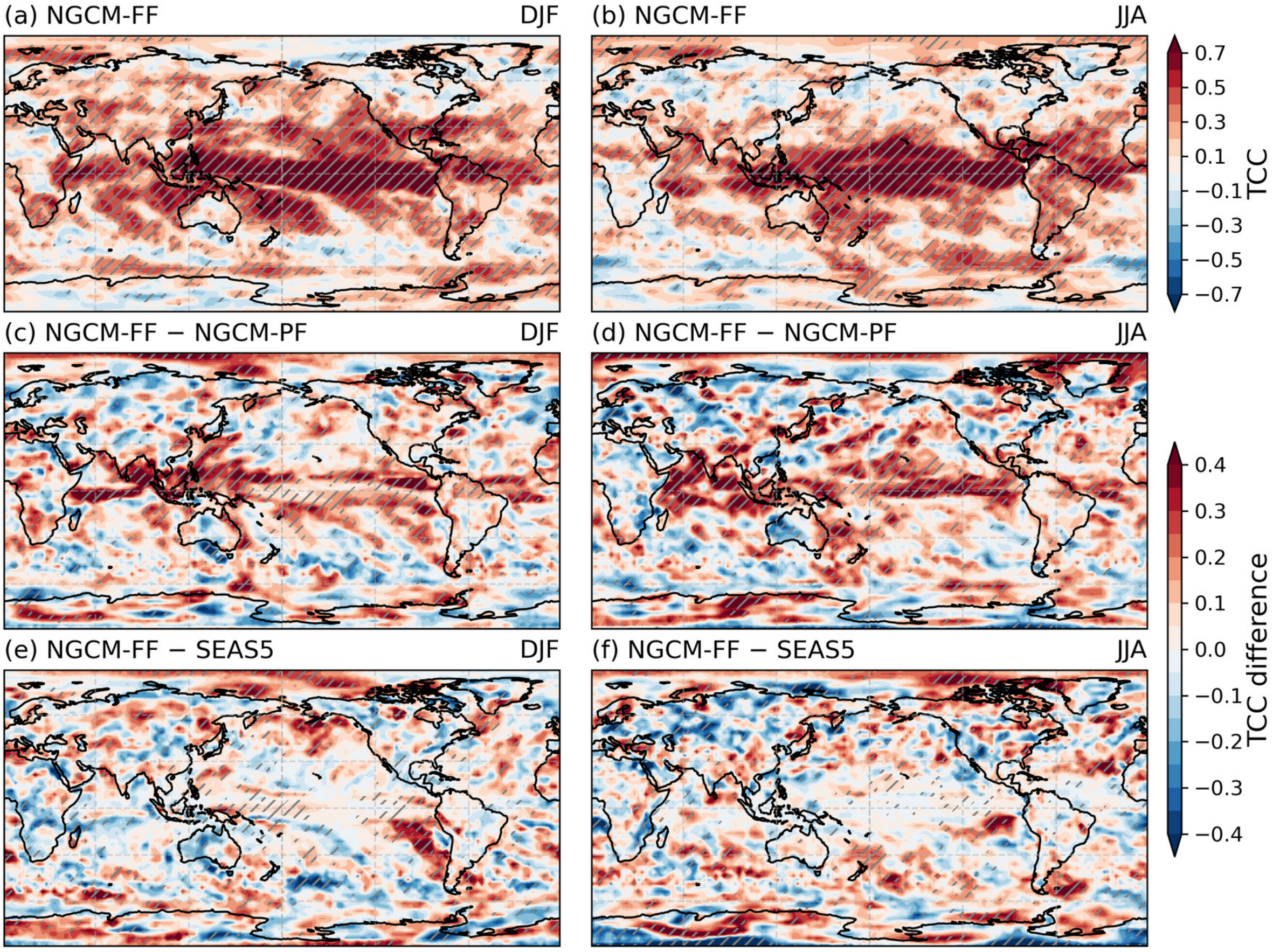

**Fig. 3. Correlation skill for precipitation anomalies. a** Temporal correlation coefficients (TCC) between the ensemble mean of predicted boreal winter (DJF) seasonal anomalies from NGCM-FF and GPCP during 1981–2024. **c, e** As in a, but for the difference in TCC between NGCM-FF and NGCM-PF, and between NGCM-FF and SEAS5, respectively. **b, d, f** As in a, c, e, but for boreal summer (JJA). Hatched areas are significant at the 90% confidence level.

Beyond deterministic correlation skills, the reliability diagrams indicate that NGCM-FF generally provides better-calibrated probabilities of positive precipitation anomalies in both DJF and JJA (Figs. S7–8), although all three systems are overconfident: observed frequencies exceed forecast probabilities at the low end and fall below them at the high end. NGCM-PF shows the flattest reliability curves, particularly in the tropics, whereas SEAS5 generally performs between the two NeuralGCM configurations. NGCM-FF and SEAS5 are more similar in JJA than in DJF, especially in the tropics. Extratropical reliability curves are generally flatter, with pronounced overconfidence at high forecast probabilities. The sharpness curves show that intermediate probabilities dominate, particularly in the extratropics, whereas tropical forecasts span a broader probability range. NGCM-PF issues extreme probabilities more frequently than NGCM-FF, especially in the tropics, but its poorer reliability indicates that this greater sharpness is accompanied by excessive confidence.

The spread–error diagrams indicate that NGCM-FF achieves the closest overall agreement between spread and error globally, with spread/RMSE ratios of approximately 1.04 in both seasons (Figs. S9–10). However, it tends to become overdispersive at large ensemble spreads, particularly globally and in the tropics. SEAS5 is consistently underdispersive across regions and seasons, with ratios of 0.84–0.89. NGCM-PF exhibits substantial underdispersion globally and in the tropics, where its ratios decrease from 0.74 in DJF to 0.68 in JJA. Regional exceptions are evident: NGCM-PF approaches overall spread–error equality in the northern extratropics during DJF, while both NeuralGCM configurations have excessive overall spread in the southern extratropics during JJA. Together, these metrics indicate that NGCM-FF performs better in terms of uncertainty calibration.

## Winter precipitation over the United States

We use two exploratory regional case studies to examine circulation features associated with spatial differences in precipitation skill. We selected the regions after examining the global skill maps, taking into account the local importance of seasonal precipitation. For DJF, we consider the western United States (US), where the climatological wet season is in the winter. NGCM-FF and SEAS5 have broadly similar precipitation TCC patterns, but NGCM-FF shows higher correlations over much of the western US, lower correlations over parts of the central US, and mixed differences in the east (Figs. 4a-c). This improvement is particularly important for water resource management in the western US, where water resources rely heavily on cool-season precipitation, which remains challenging to predict[21,22]. RMSE and RPSS show similar, spatially heterogeneous differences, with somewhat different locations showing significant differences (Fig. S11). We next examine North Pacific circulation and its background state as potential contributors to the western US skill gains.

North Pacific circulation variability strongly influences US winter precipitation[9,23], including through the Pacific–North American (PNA) teleconnection[24-26]. Both systems predict Z500 anomalies across much of the North Pacific–North American sector (Figs. 4d-e). Relative to SEAS5, NGCM-FF has lower tropical Z500 skill but higher skill over parts of the North Pacific and North America, including regions near the extratropical PNA action centers (Fig. 4f). The PNA index (see Methods) can measure this circulation pattern: ensemble-mean TCC is 0.73 for NGCM-FF and 0.67 for SEAS5, with both correlations significant at $p < 0.01$. Although the PNA index TCC does not differ significantly between the two systems, NGCM-FF has higher TCCs at the North Pacific (0.76 vs. 0.70) and western Canada (0.57 vs. 0.46) action centers, significant at the 90% confidence level, which are more relevant to western US precipitation. The higher correlation for NGCM-FF is consistent with improved prediction of circulations relevant to western US precipitation.

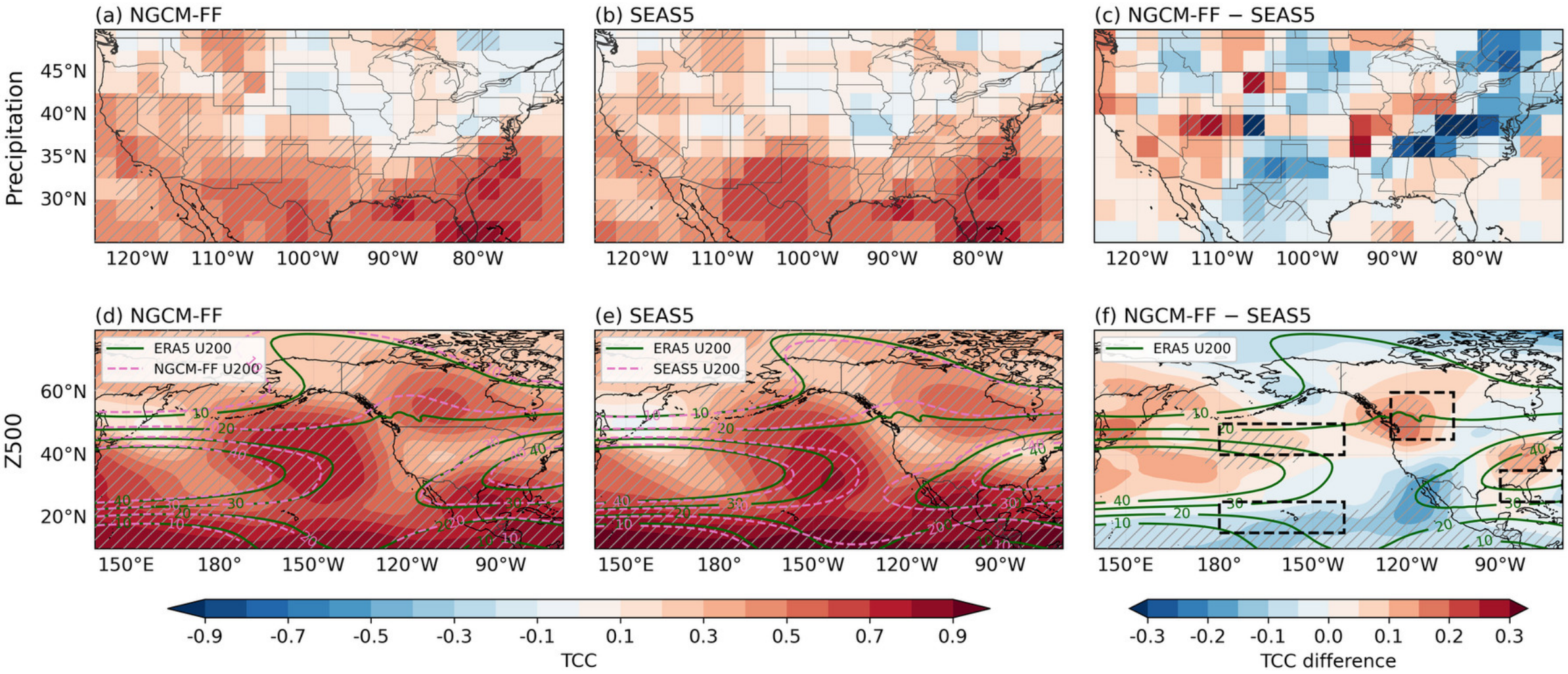

**Fig. 4. Boreal winter (DJF) precipitation and 500-hPa geopotential height (Z500) forecast skill over the United States and North Pacific.** TCCs of ensemble-mean seasonal precipitation anomalies (the first row) and Z500 anomalies (the second row) for **a, d** NGCM-FF, **b, e** SEAS5, and **c, f** NGCM-FF minus SEAS5. Precipitation is evaluated against GPCP and Z500 against ERA5. Hatches in the first two columns indicate correlations significant at the 90% confidence level. In panels c and f, hatches indicate locations with a bootstrap 90% confidence interval excluding zero. Solid green contours in d-f show ERA5 U200 climatology (10, 20, 30, and 40 $m\ s^{-1}$); dashed pink contours in d and e show the corresponding forecast climatology. Dashed boxes in f mark the four PNA action-center regions.

The possible mechanism of the difference in North Pacific atmospheric circulation forecast is further investigated. We first compare the climatological upper-tropospheric jets, which shape the background flow for Rossby-wave propagation. NGCM-FF reproduces the North Pacific U200 climatology more closely than SEAS5 (Figs. 5a-c). In SEAS5, the North Pacific jet is stronger and extends farther east, while the North American jet extends farther west, reducing the separation between the two sectors. Peings et al.[27] identified similar background-flow biases in dynamical seasonal prediction systems and linked them to distorted North Pacific waveguides and downstream teleconnections affecting southwest US precipitation. This motivates examining whether the background-flow differences here coincide with differences in the location and energetics of North Pacific circulation anomalies.

We apply empirical orthogonal function (EOF) analysis independently to each system’s DJF-mean North Pacific Z500 anomalies (see Methods). EOF1 explains 39.4% of the variance in ERA5, 39.8% in NGCM-FF, and 44.2% in SEAS5 (Figs. 5a-c). The ERA5 pattern has its main anomaly center over the northeastern Pacific, downstream of the climatological jet core. NGCM-FF reproduces this location, with a somewhat larger amplitude, whereas SEAS5 has a stronger pattern whose main center is displaced westward. Thus, the leading variability in NGCM-FF is spatially closer to ERA5 than that in SEAS5.

Previous work has highlighted the importance of internally generated circulation variability and barotropic energy conversion near the North Pacific jet exit for winter precipitation predictability over the western US[25,28]. Barotropic energy conversion (CK; see Methods) provides a diagnostic of energy exchange between the background flow and circulation anomalies. Zonal deceleration near a jet exit can favor transfer of mean-flow kinetic energy to anomalies, although the full conversion also depends on other mean-flow gradients and the anomaly structure[29]. In ERA5, positive mean CK is concentrated near the North Pacific jet exit (Fig. 5d). NGCM-FF has a relatively small positive CK bias there, whereas SEAS5 has a larger positive bias extending into the central North Pacific, closer to the jet core (Figs. 5e-f). The EOF1-associated CK reproduces the main positive conversion feature and much of this intersystem contrast (Figs. 5g-i), linking the leading Z500 structure to the spatial distribution of energy exchange. The CK bias in SEAS5 may be linked to its biased background jet. The excessive zonal extension of the jet is associated with weaker deceleration near its exit, potentially reducing the preferential concentration of positive barotropic energy conversion there. Together with the overly strong background flow, this altered jet structure may favor a broader distribution of CK along the jet, contributing to biases in the spatial organization of North Pacific circulation anomalies. The correspondence between jet, Z500 EOF1, and CK biases supports a possible pathway through which background-flow errors affect North Pacific variability and downstream precipitation prediction.

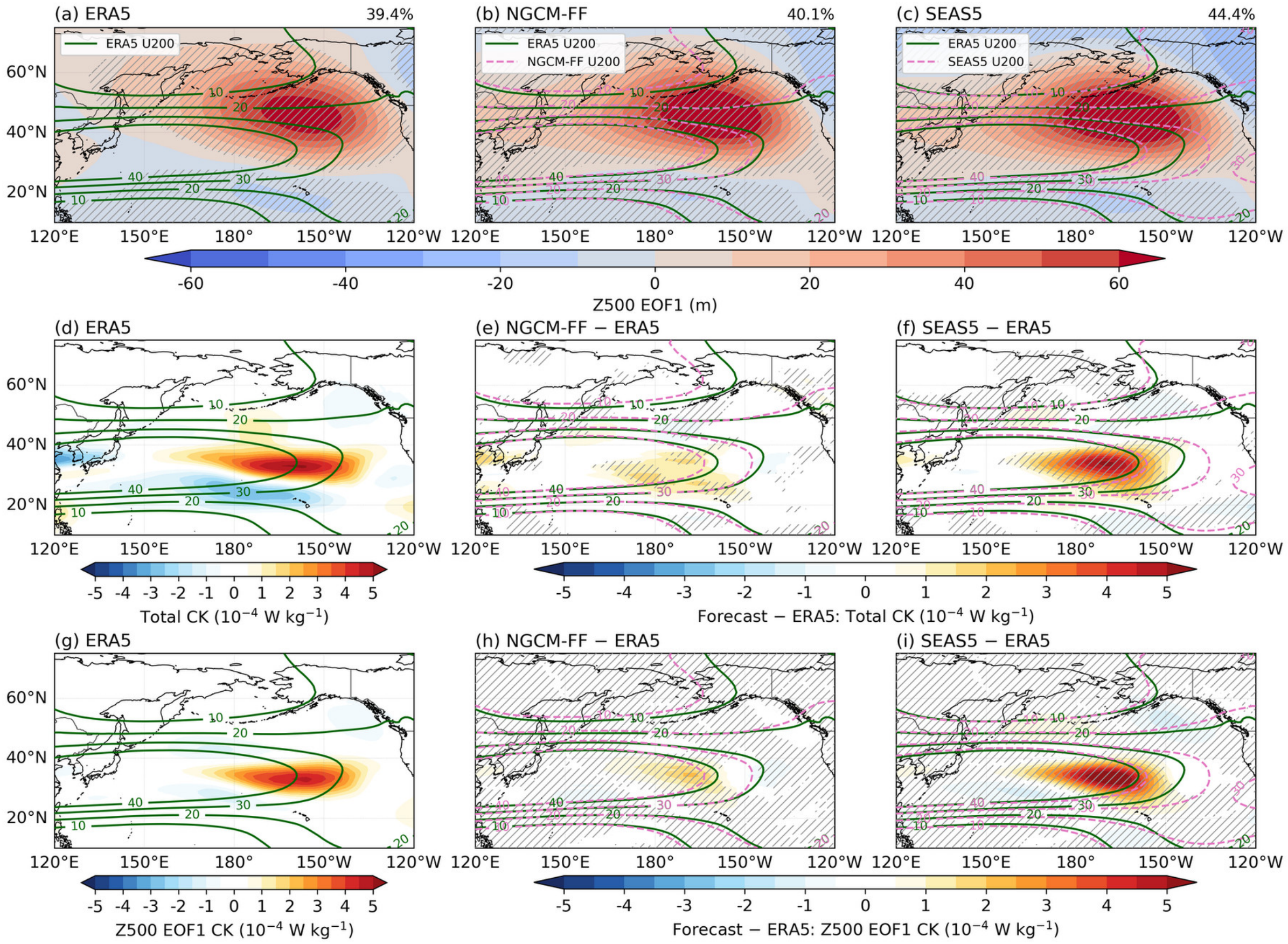

**Fig. 5. The leading mode of 500-hPa geopotential height (Z500) and barotropic energy conversion in boreal winter (DJF).** **a-c** Z500 anomalies (m) regressed on each system’s own standardized first principal component (PC1), for ERA5, NGCM-FF, and SEAS5, respectively. Empirical orthogonal functions (EOFs) are independently fitted to anomalies over 120°–240°E, 10°–75°N. Percentages give the explained variance. **d-f** Mean DJF 200-hPa barotropic energy conversion (CK; $10^{-4}$ W $kg^{-1}$) averaged during the evaluation period, and **g-i** CK regressed on each system’s own Z500 EOF1. In the CK rows, the first column shows ERA5; the second and third columns show NGCM-FF minus ERA5 and SEAS5 minus ERA5, respectively. Solid green contours show ERA5 200-hPa zonal wind climatology (U200; 10, 20, 30, and 40 m $s^{-1}$); dashed pink contours in the forecast columns show the corresponding forecast U200 climatology. Hatched areas are significant at the 90% confidence level.

## Summer precipitation over the Tibetan Plateau and surrounding regions

The JJA case study focuses on the Tibetan Plateau and surrounding regions (TPSR), including Southwest China and Northeast India, where the global comparisons identify regional precipitation skill gains. The Tibetan Plateau and adjacent high mountain ranges form the Asian water tower and sustain major Asian river systems and downstream water resources[30,31]. Seasonal precipitation prediction is particularly challenging over this region for dynamical models[32]. NGCM-FF has higher TCC than SEAS5 over parts of the southern and eastern TPSR (Figs. 6a-c), accompanied by localized reductions in RMSE and increases in RPSS (Fig. S12). The differences remain spatially heterogeneous, with improvements and degradations across the broader domain. We investigate the circulation associated with these contrasts, focusing on the East Asian subtropical jet (EASJ).

The precipitation skill gains coincide with higher U200 skill in parts of the EASJ region (Figs. 6d-f). Variations in the jet’s strength and position can modulate TPSR precipitation through changes in moisture convergence and ascent[33-37]. Independent EOF analyses of JJA U200 anomalies distinguish two aspects of jet variability. EOF1 is a meridional dipole associated primarily with north–south jet displacement and explains more than 30% of the variance in each system (Fig. S13). PC1 correlations with ERA5 are similar: 0.47 for NGCM-FF and 0.49 for SEAS5 (both $p < 0.01$). EOF2 has a meridional tripole with a central loading near the jet core and exit, representing changes in jet strength and zonal extent and explaining approximately 18–20% of the variance (Figs. 7a–c). PC2 correlation is significantly larger in NGCM-FF (0.56, $p < 0.01$) than in SEAS5 (0.20, $p > 0.10$). PC2 is associated with a north–south dipolar pattern in TPSR precipitation, although the regression pattern in SEAS5 is slightly shifted meridionally (Fig. S14). Projecting both forecast systems onto the ERA5 U200 EOFs yields similar results: PC1 TCCs of 0.45 for NGCM-FF and 0.49 for SEAS5, and PC2 TCCs of 0.55 for NGCM-FF and 0.02 for SEAS5. This comparison using a common observed basis further supports NGCM-FF’s advantage in predicting the second mode of jet variability. These results identify jet-strength and extension variability as a potential contributor to the regional skill differences.

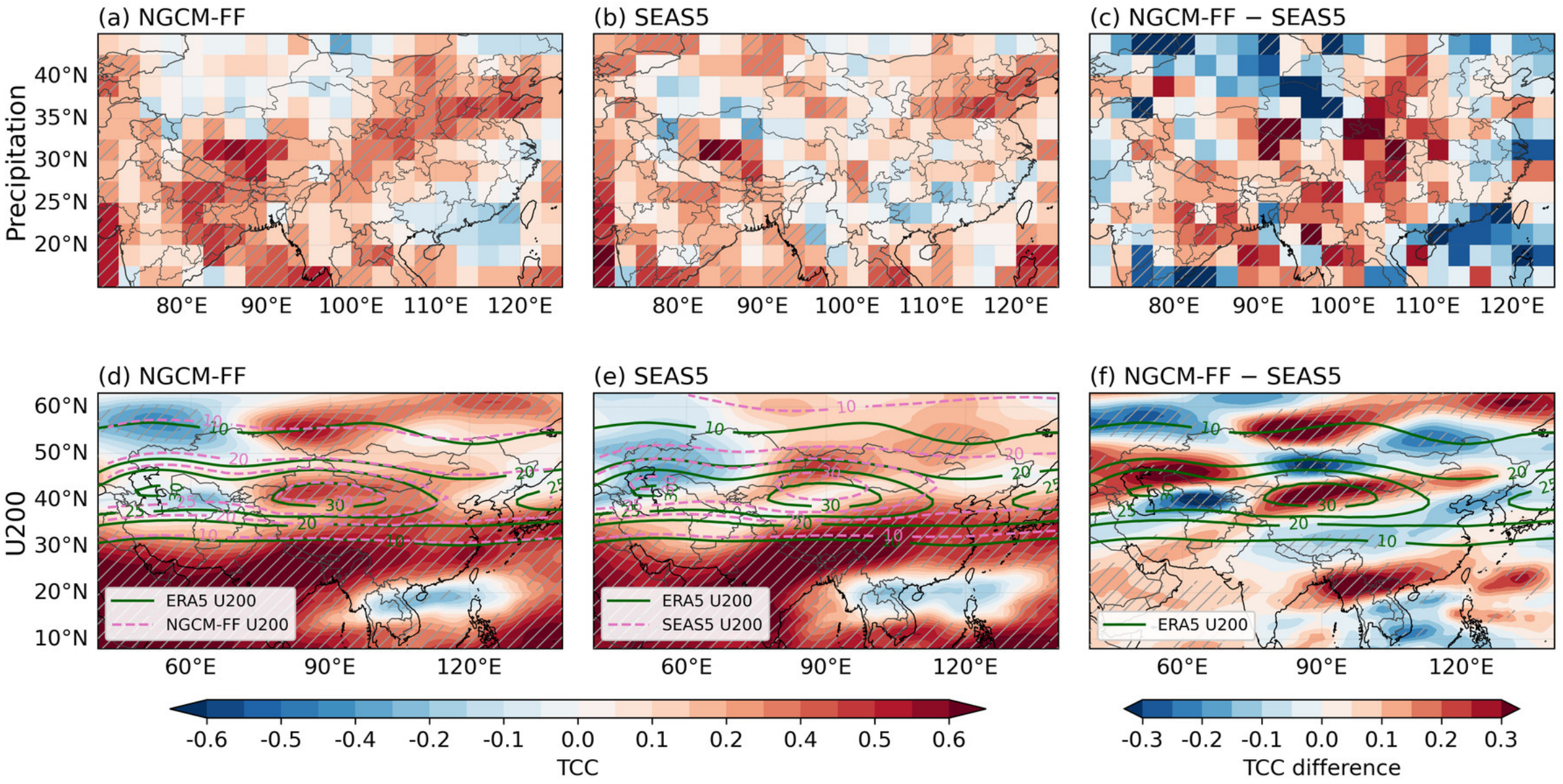

**Fig. 6. Boreal summer (JJA) precipitation and 200-hPa zonal wind (U200) forecast skill over the Tibetan Plateau and surrounding regions and Asia.** As in Fig. 4, but for JJA precipitation over the **a-c** TPSR and **d-f** U200 over Asia. The hatching conventions and their interpretation follow Fig. 4.

The substantial skill gap may reflect differences in the sources of PC2 predictability. To examine these differences, we correlate each system’s PC2 with JJA SST anomalies. NGCM-FF and SEAS5 share the same forecast SST anomalies, but their PC2–SST relationships differ markedly over the western North Pacific (WNP). In SEAS5, U200 PC2 is strongly correlated with a WNP SST dipole that is weak or absent in the corresponding ERA5 and NGCM-FF patterns (Figs. 7d-f). This contrast may be linked to the excessive eastward extension of SEAS5 U200 EOF2 into the WNP. The westerly anomalies extending into 40°–50°N are accompanied by pronounced transient-eddy forcing, as indicated by the E-vector divergence (Fig. S15c). The associated eddy-induced geopotential-height tendencies are consistent with cyclonic forcing to the north and anticyclonic forcing to the south (Fig. S15f). This circulation configuration can contribute to the WNP SST dipole[38,39]. In ERA5 and NGCM-FF, the corresponding eddy-forcing patterns are weaker or differently organized, consistent with the more limited eastward extension of their wind anomalies (Figs. S15a-b, d-e). These contrasts suggest that the excessive extension of SEAS5 circulation anomalies into the WNP may promote an anomalous atmospheric imprint on SST, providing a pathway for circulation–SST coupling.

The SST anomalies can, in turn, influence atmospheric circulation and reinforce the coupled anomalies. We define a WNP SST dipole index using the two regions marked by black boxes in Fig. 7f (WNPSSTI; see Methods). In SEAS5, the SST dipole is associated with an enhanced meridional air-temperature gradient in the jet region (Fig. S16c), consistent with stronger tropospheric baroclinicity that can help sustain the westerly anomalies. Such a positive feedback between SST and atmospheric circulation has been documented in previous studies[39]. Consistent with this mechanism, the wind anomalies associated with WNPSSTI extend westward into inland East Asia in SEAS5 and resemble its U200 EOF2 pattern (Fig. 7i), whereas their westward extension is weaker in ERA5 and NGCM-FF (Figs. 7g-h; S16a-b). Differences in PC2–SST relationships also occur over the eastern Pacific, Maritime Continent, and Indian Ocean and may contribute to the forecast skill contrast. Preliminary analyses, however, show intersystem differences in the U200 responses to these tropical SST anomalies that appear insufficient to account for the skill gap (figure not shown). To further assess the role of the WNP SST dipole, we calculate PC2 TCC after linearly removing the WNPSSTI-associated component. NGCM-FF skill changes only slightly, from 0.56 to 0.53, whereas SEAS5 skill increases from 0.20 to 0.32, with the adjusted correlation significant at $p < 0.05$. Together, these results support an unfavorable contribution of the WNP SST dipole, coupled with the overly eastward-extended circulation anomalies, to SEAS5 PC2 prediction skill. This biased coupling offers a physical explanation for part of the circulation skill gap and its association with TPSR precipitation prediction.

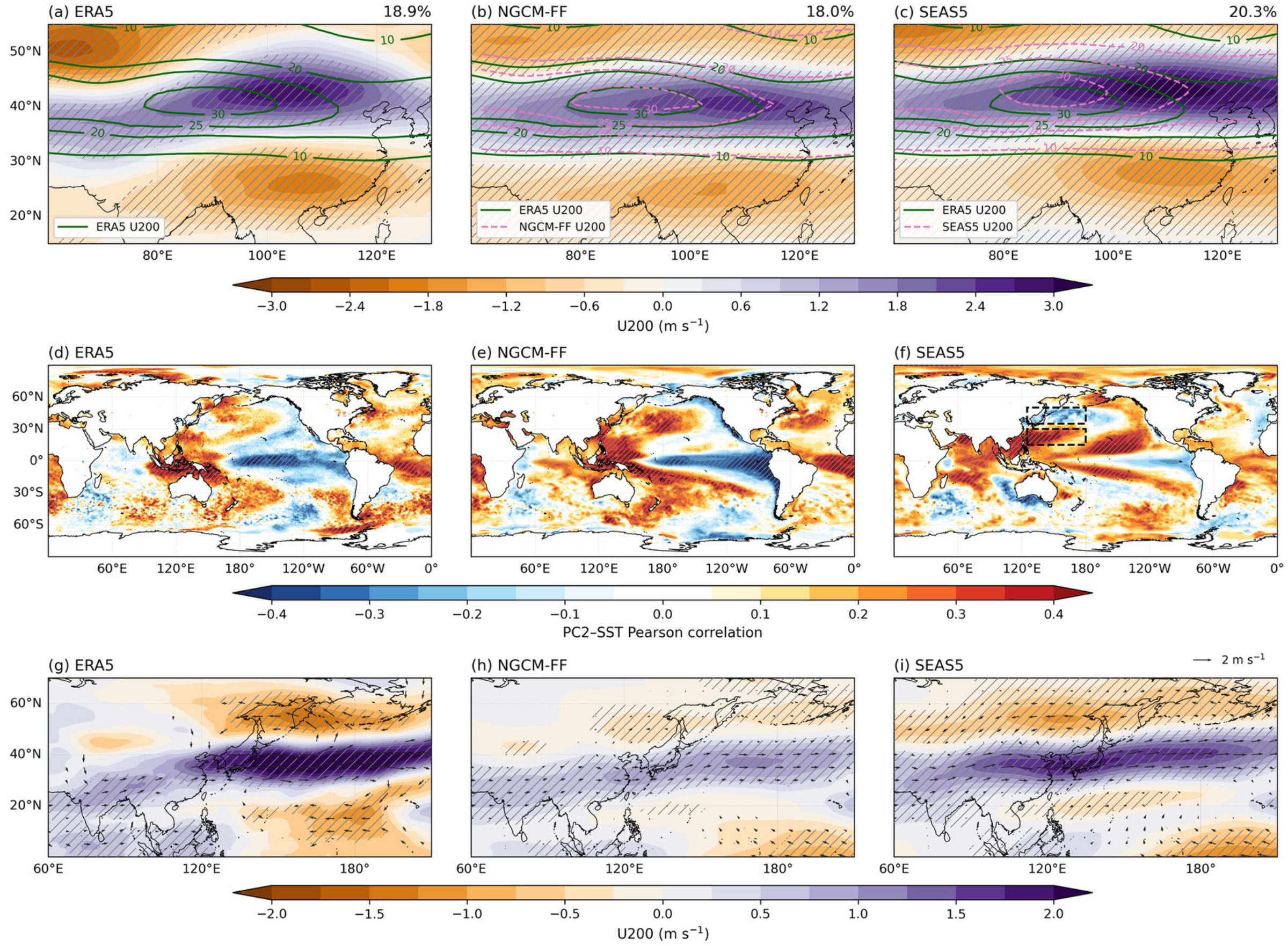

**Fig. 7. Second East Asian U200 mode and associated SST and circulation anomalies in boreal summer (JJA).** Columns show ERA5, NGCM-FF, and SEAS5. **a-c** U200 anomalies (m $s^{-1}$) regressed on each system’s own standardized second principal component (PC2). EOFs are fitted independently to anomalies over 60°–130°E, 15°–55°N; percentages indicate explained variance. Solid green contours show ERA5 JJA U200 climatology (10, 20, 25, and 30 m $s^{-1}$); dashed pink contours show the corresponding forecast climatology. **d-f** Pearson correlations between PC2 and JJA SST anomalies. Forecast PCs and SST are ensemble means. Boxes in f define the regions of the western North Pacific (WNP; 125°–180°E, 15°–30°N and 125°–180°E, 35°–50°N) SST dipole index (WNPSSTI). **g-i** U200 (shading; m $s^{-1}$) and 200-hPa horizontal wind (vectors; m $s^{-1}$) regressed on the standardized WNPSSTI. Forecast wind and index members are averaged before regression; both forecast systems use SEAS5 SST and indices. Hatched areas are significant at the 90% confidence level. Wind vectors are displayed only where either the zonal or meridional component is significant at the 90% confidence level.

The excessive eastward extension of SEAS5 EOF2 may, in turn, originate in biases in the climatological subtropical jet. In ERA5, the longitude-dependent maximum climatological U200 exhibits a primary peak near 90°E over East Asia and a secondary peak near 145°E over the WNP (Fig. S17). Both forecast systems broadly reproduce the primary peak, but the secondary peak is weaker in NGCM-FF and absent in SEAS5. As discussed above, zonal deceleration near the jet exit can favor the transfer of kinetic energy from the background flow to circulation anomalies, whereas zonal acceleration can oppose the zonal contribution to this conversion. In ERA5, acceleration on the western flank of the secondary WNP maximum may therefore help constrain the downstream extension of circulation anomalies, consistent with the CK distribution (Fig. S18a). In SEAS5, the absence of this maximum weakens that energetic constraint, potentially allowing anomalies to extend farther downstream and contributing to the positive CK bias over the WNP (Fig. S18c). This provides a pathway linking the biased background jet to the excessive zonal extent of U200 EOF2, distorted WNP circulation–SST coupling, and reduced circulation and precipitation prediction skill. NGCM-FF also exhibits positive CK biases downstream of the East Asian jet exit, consistent with its underestimated WNP wind maximum, but these biases are smaller overall (Fig. S18b). Its closer representation of the background jet and associated energy exchange may thus reduce the impact of the biased coupling and help preserve the prediction skill of the jet-related circulation mode.

# Discussion

This study evaluates how forecast-evolving ocean and sea-ice boundaries extend the seasonal prediction capabilities of a precipitation-capable hybrid dynamical–AI atmospheric model. NeuralGCM driven by SEAS5 SST and SIC anomalies superimposed on an ERA5 climatology (NGCM-FF) improves circulation and precipitation skill relative to persisted anomalies, with the largest gains in the tropics. Across DJF and JJA hindcasts initialized during 1981–2024, NGCM-FF achieves broadly similar correlation skill to SEAS5 in many regions and improved ensemble uncertainty calibration, although relative performance varies by variable and region. These results demonstrate the value of supplying hybrid AI atmospheric models with evolving boundary forecasts and motivate examining how their atmospheric responses shape regional skill.

The regional diagnostics connect precipitation skill differences to the structure and energetics of jet-related circulation variability. In boreal winter, NGCM-FF more closely reproduces the North Pacific jet and the location of the leading Z500 anomaly center, alongside a higher PNA index correlation than SEAS5. The background-flow biases alter where circulation anomalies extract kinetic energy, affecting the organization of atmospheric variability relevant to western US precipitation. In boreal summer, a clear contrast in forecast skill emerges for the second East Asian U200 mode, which represents variations in jet strength and zonal extent. In SEAS5, the absence of the secondary wind-speed maximum favors an excessive eastward extension of this mode, contributing to biased circulation–SST relationships, particularly over the WNP. The smaller corresponding biases in NGCM-FF likely contribute to its higher precipitation forecast skill over the Tibetan Plateau and surrounding regions. Together, the diagnostics support a pathway linking background-jet structure and energy exchange to regional prediction skill. Extending these diagnostics to other regions would help clarify the processes underlying skill gains or losses and guide further improvements in hybrid seasonal prediction.

We exclude the first forecast month to reduce sensitivity to initialization differences and assess training-period overlap separately by omitting 2001–2018 from the precipitation verification. The resulting global and regional TCC and RPSS patterns are broadly consistent with the full-period evaluation (Figs. S19–S21). This check addresses the global precipitation results, while separate regional and circulation diagnostics would further characterize their sensitivity to the evaluation period. The consistency across periods supports the robustness of the broad precipitation skill patterns and provides a basis for further assessments of temporal generalization.

The NGCM-FF-raw experiment helps distinguish the effects of replacing the boundary climatology from differences in atmospheric response. It prescribes raw SEAS5 SST and SIC, including their mean-state biases, while retaining the NeuralGCM atmosphere. Its overall forecast skill is close to, but slightly lower than, that of NGCM-FF (Fig. S22). With climatology replacement, NGCM-FF shows lower mean-state biases than NGCM-FF-raw and SEAS5, particularly in U200, while NGCM-FF-raw’s circulation and precipitation bias structures are closer to NGCM-FF and are distinct from SEAS5 (Figs. S23–S24). Thus, prescribing the SEAS5 boundary state does not reproduce the SEAS5 atmospheric climatology. The comparison with SEAS5 also encompasses differences in coupling and other model components. Another possible contributor is that NeuralGCM’s neural-network parameterizations, trained on reanalysis and satellite precipitation observations, may represent precipitation-related processes more effectively than SEAS5’s conventional parameterizations, thereby contributing to its regional precipitation skill gains. These results support contributions from both boundary mean-state correction and the atmospheric model itself, highlighting their joint importance for realistic circulation and regional seasonal prediction.

The NGCM-EF experiment, driven by daily ERA5 SST and SIC, provides a perfect-boundary benchmark for assessing potential skill within the present atmosphere-only configuration. Relative to NGCM-FF, additional gains are prominent over extratropical oceans, whereas improvements over land are more limited and spatially heterogeneous (Figs. S25–S27). NGCM-EF still underperforms SEAS5 for some variables, notably tropical Z500. Observed boundaries remove ocean forecast errors, but atmospheric model errors, internal variability, and missing feedbacks continue to influence skill. The results identify scope for improvement through more accurate ocean forecasts. Further gains over land therefore call for progress in both boundary prediction and the processes linking large-scale circulation to regional precipitation.

The atmosphere-only model points to directions for further development. Two-way air–sea interactions influence climate variability and seasonal predictability[2,40-42], whereas NeuralGCM cannot feed atmospheric anomalies back onto its prescribed SST and sea-ice trajectories. The summer diagnostics illustrate how the quality of coupling matters alongside its inclusion: a biased circulation–SST relationship can adversely affect prediction of a regional circulation mode. The absence of interactive land-surface processes may also constrain seasonal memory and land–atmosphere feedbacks. Developing physically consistent ocean, sea-ice, and land coupling offers a route to improving hybrid seasonal forecasts. ACE2-SOM and ACE2-NEMO demonstrate the feasibility of coupling an ML atmospheric emulator to a slab ocean and a full-depth dynamical ocean, respectively[43,44]. Coupled-model developments also include DLESyM, which couples learned atmospheric and SST models to produce stable long-term climate simulations[45], and FengShun-CSM, which integrates atmospheric, oceanic, land, and sea-ice variables for skillful subseasonal prediction [46]. These advances motivate pairing NeuralGCM with AI ocean forecasts, which could reduce the computational cost of generating evolving ocean boundary conditions. The atmosphere-only setup in this study can serve as a baseline that coupled hybrid models can be measured against.

The present study provides a basis for this development by demonstrating the value of forecast-evolving boundaries in a hybrid seasonal prediction system and diagnosing how atmospheric mean states and variability shape regional skill. Building on established two-tier forecasting principles, our experiments show how operational ocean forecasts can support an alternative atmospheric prediction pathway that complements the coupled system supplying them. With SEAS5 boundary forecasts already available, NeuralGCM could provide additional atmospheric ensemble members at relatively low inference cost. Combining accurate boundary forecasts with realistic atmospheric variability and Earth-system feedbacks offers a promising route towards more skillful and efficient hybrid seasonal prediction.

# Methods

## Data

Observational monthly precipitation data are from the GPCP dataset at a $2.5° \times 2.5°$ grid[47]. The ground truth for atmospheric variables is obtained from the European Centre for Medium-Range Weather Forecasts (ECMWF) Reanalysis version 5 (ERA5) with a $1.0° \times 1.0°$ grid spacing[48].

## The NeuralGCM model

NeuralGCM is a hybrid physics-AI atmospheric model that integrates a differentiable dynamical core for atmospheric dynamics with a neural network that parameterizes unresolved sub-grid processes[16]. The NeuralGCM model requires prescribed sea surface temperature (SST) and sea ice concentration (SIC) as lower-boundary forcings. As precipitation is one of the most important predictands in this study, we use a 2.8° stochastic version that can output precipitation[49]. This version of NeuralGCM was trained on ERA5 for atmospheric variables and evaporation and the Integrated Multi-Satellite Retrievals for Global Precipitation Measurement (IMERG) V07 “final” dataset for precipitation. The data from 2001 to 2018 were used for model training. Although there are other versions of NeuralGCM with a higher resolution, those versions do not include precipitation. Previous evaluations have demonstrated NeuralGCM’s ability to represent low-frequency atmospheric variability and its associated teleconnections[50], as well as atmospheric responses to SST forcing[51].

## Seasonal forecasts

We introduce a forecast-forced strategy to run NeuralGCM (NGCM-FF) in which SST and SIC evolve according to forecasted daily anomalies from SEAS5 while also following the ERA5 climatological cycle. The SST and SIC anomalies are calculated by subtracting the daily SEAS5 climatology, defined as the long-term 25-member mean from 1991 to 2020. These anomalies are added to the ERA5 calendar-day climatology to reconstruct the boundary conditions. The reconstructed SIC is clipped to the range between 0 and 1, and SST is constrained to a minimum of 271.35 K (−1.8°C). The NeuralGCM ensemble forecasts are generated twice per year, on May 1 and November 1, respectively, from 1981 to 2024. The initial conditions are from ERA5, perturbed by random Gaussian noise generated within the NeuralGCM architecture. The NeuralGCM is run for 4 months, with the global-mean log surface pressure held fixed to reduce long-term drift and increase stability. SEAS5 has 25 members before 2017 and 51 after. To avoid the impact of varying ensemble size, we only use the first 25 members for both SEAS5 and NeuralGCM throughout the evaluation period. Each NeuralGCM member is driven by a different trajectory of SST and SIC anomalies but shares the same ERA5 climatology.

To avoid unfair comparisons with SEAS5 due to different initial conditions and the fact that NeuralGCM has seen the ERA5 states during its training period, we skip the first month and focus primarily on the seasonal mean over the remaining 3 months (namely June–August and December–February), with the lead time ranging from 1 to 3 months. We believe such a consideration can ensure a fairer comparison because the memory of the initial condition largely vanishes within one month. As a baseline, the same NeuralGCM model has been driven by simplified boundary forcings with persistent initial anomalies and ERA5 climatology (NGCM-PF). All the other set-ups are the same. For sensitivity experiments, we further conduct two groups of NeuralGCM runs: NeuralGCM driven by raw SEAS5 boundary conditions without modifying SST and SIC climatology (NGCM-FF-raw), and NeuralGCM driven by ERA5 SST and SIC (NGCM-EF), as the upper bound of NeuralGCM’s performance.

The SEAS5 seasonal forecast products provided by the ECMWF are used as a pure physics-based baseline[3]. The SEAS5 system has coupled atmospheric, ocean, and sea ice models.

SEAS5 atmospheric initial conditions are obtained from ERA-Interim for 1981–2016 and ECMWF operational analyses from 2017 onward.

Considering the availability of variables in both NeuralGCM and SEAS5, the following variables are evaluated: geopotential height, zonal and meridional winds, temperature, and specific humidity at pressure levels, and precipitation. All pressure-level variables have been regridded to a $1.0° \times 1.0°$ grid, and precipitation has been regridded to GPCP’s $2.5° \times 2.5°$ grid using a conservative interpolation. The predicted anomalies are relative to their own lead-time-dependent climatology, averaged over the 25-member ensemble forecasts initialized during 1991–2020.

## Evaluation metrics

To assess the performance of the seasonal forecast systems, we employ a suite of deterministic and probabilistic metrics.

To quantify the overall accuracy and magnitude of the error between the anomalies of the ensemble mean and ground truth, the temporal correlation coefficient (TCC) and root mean square error (RMSE) are calculated as follows:

$$TCC = \frac{\sum_{i=1}^{n}(O_i - \bar{O})(P_i - \bar{P})}{\sqrt{\sum_{i=1}^{n}(O_i - \bar{O})^2}\sqrt{\sum_{i=1}^{n}(P_i - \bar{P})^2}} \tag{1}$$

$$RMSE = \sqrt{\frac{1}{N}\sum_{i=1}^{N}(P_i - O_i)^2} \tag{2}$$

where $O$ and $P$ denote the observed and predicted values, $N$ is the total number of paired forecasts and observations.

The ranked probability skill score (RPSS) is used to evaluate probabilistic forecasts of seasonal precipitation anomalies across three equiprobable categories: below-normal, near-normal, and above-normal. Category thresholds were defined by the 33rd and 67th percentiles using leave-one-year-out cross-validation, with forecast and observed terciles estimated separately from all years except the target initialization year. For each year and grid point, the ranked probability score (RPS) is calculated as the sum of squared differences between the cumulative forecast and observed category probabilities. The multi-year RPSS was then defined as

$$RPSS = 1 - \frac{\sum_{i=1}^{N} RPS_{prediction}}{\sum_{i=1}^{N} RPS_{climatology}} \tag{3}$$

where the climatological reference assigned equal probabilities (1/3, 1/3, 1/3) to the three categories. An RPSS of 1 indicates a perfect forecast, 0 indicates performance equivalent to climatology, and negative values indicate lower skill than climatology.

Reliability diagrams are used to assess the calibration of forecast probabilities for positive precipitation anomalies by comparing forecast probabilities with the corresponding observed event frequencies within probability bins. Perfect reliability is represented by the 1:1 diagonal. Points below the diagonal indicate overforecasting, whereby the predicted event probability exceeds the observed frequency, whereas points above the diagonal indicate underforecasting. A curve flatter than the diagonal, lying above it at low forecast probabilities and below it at high probabilities, indicates overconfidence: low probabilities are too low and high probabilities are too high. Conversely, a steeper curve with the opposite crossing pattern indicates underconfidence.

Sharpness is assessed using the relative frequency with which forecasts fall within each probability bin, shown by the gray curves on the right axis. These frequencies are normalized to sum to one within each region. More frequent probabilities near 0 or 1 indicate greater sharpness, whereas concentration at intermediate probabilities indicates less decisive forecasts. Sharpness characterizes the forecasts themselves and does not establish their accuracy; greater sharpness is desirable only when accompanied by reliable probabilities.

The spread–error relationship is used to assess whether ensemble spread adequately represents uncertainty in seasonal precipitation predictions. For each forecast system and region, samples pooled across initializations and grid points are ranked by ensemble spread and divided into 20 bins. Within each bin, spread is calculated as the square root of the area-weighted mean ensemble variance, and error as the area-weighted RMSE of the ensemble-mean precipitation anomaly relative to GPCP observations. The 1:1 diagonal indicates agreement between spread and RMSE; points above the diagonal indicate underdispersion, whereas points below indicate overdispersion. An overall spread-to-RMSE ratio is also calculated for each region, with values below and above unity indicating insufficient and excessive spread, respectively.

The significance test for correlations is based on a two-tailed Student’s $t$ test, and the differences between two forecast systems are assessed by 1000 times of bootstrapping resampling. For bootstrapping, differences are considered significant when the two-sided 90% confidence interval excludes zero.

## Empirical orthogonal function

Empirical orthogonal function (EOF) analysis is performed separately for ERA5, NGCM-FF, and SEAS5 during 1981–2024 to identify dominant atmospheric circulation modes. The EOF is applied to DJF Z500 anomalies over 120–240°E, 10–75°N and JJA U200 anomalies over 60–130°E, 15–55°N, respectively. ERA5 EOFs were fitted to 44 annual seasonal fields. For each forecast system, the seasonal anomalies from 25 ensemble members are pooled and regridded to the ERA5 grid, yielding 1100 samples. Anomalies are multiplied by the square root of the cosine of latitude to account for grid-cell area. The principal components (PCs) are standardized using each dataset’s mean and standard deviation.

## Barotropic energy conversion

Barotropic energy conversion (CK) was used to diagnose the exchange of kinetic energy between the seasonal climatological flow and circulation anomalies at 200 hPa, following Kosaka and Nakamura[29]. A positive CK represents the conversion of kinetic energy from mean flow to anomalies. The CK is formulated as

$$CK = \frac{v'^2 - u'^2}{2}\left(\frac{\partial \bar{u}}{\partial x} - \frac{\partial \bar{v}}{\partial y}\right) - u'v'\left(\frac{\partial \bar{u}}{\partial y} + \frac{\partial \bar{v}}{\partial x}\right) \tag{4}$$

Where $\bar{u}$ and $\bar{v}$ are the climatological zonal and meridional winds, $u'$ and $v'$ are corresponding seasonal mean anomalies.

## Transient eddy diagnostics

Synoptic-scale transient eddy activity is diagnosed from instantaneous horizontal winds at 300 hPa in ERA5, NGCM-FF, and SEAS5. Winds sampled at 00 and 12 UTC are placed on a common global 1° grid and filtered using a 41-point Lanczos bandpass filter retaining periods of 2–8 days[52]. Hereafter, primes denote these bandpass-filtered fluctuations, and overbars denote averages over the season.

The horizontal transient eddy momentum transport is characterized using an E-vector diagnostic, following Hoskins et al.[53] and Trenberth[54]. Specifically, the latitude-weighted horizontal components were defined as

$$E = \left[\frac{1}{2}\left(\overline{v'^2} - \overline{u'^2}\right), -\overline{u'v'}\right] cos\phi \tag{5}$$

where $u'$ and $v'$ are the zonal and meridional wind fluctuations, respectively, and $\phi$ is latitude. E-vector divergence (convergence) is accompanied by accelerated (decelerated) westerly flow, inducing cyclonic (anticyclonic) vorticity forcing to the north and anticyclonic (cyclonic) vorticity forcing to the south[54,55].

Following Lau[55] and Jiménez-Esteve and Domeisen[56], the geopotential-height tendency associated with horizontal transient-eddy vorticity-flux forcing is diagnosed as

$$\frac{\partial Z}{\partial t} = \frac{f}{g} \nabla^{-2}\left[-\nabla \cdot \left(\overline{\boldsymbol{V}'\zeta'}\right)\right] \tag{6}$$

where $Z$ is geopotential height, $f$ is the Coriolis parameter, $g$ is the acceleration of gravity, $\boldsymbol{V}' = (u', v')$, and $\zeta'$ denote relative vorticity obtained from wind fluctuations, respectively. All diagnostics are calculated separately for each forecast member before any ensemble averaging.

### Pacific–North American pattern

The Pacific–North American (PNA) pattern is a prominent mode of atmospheric variability linking circulation anomalies over the North Pacific and North America[24]. Following the National Oceanic and Atmospheric Administration (NOAA) Climate Prediction Center’s modified four-region method, we calculate a DJF PNA index from Z500 anomalies, combining area averages over 15°–25°N, 180°–140°W; 40°–50°N, 180°–140°W; 45°–60°N, 125°–105°W; and 25°–35°N, 90°–70°W with alternating signs (+, −, +, −).

### Western North Pacific SST dipole index

The western North Pacific SST dipole index (WNPSSTI) is defined as the difference between the area-weighted average of JJA SST anomalies over 15°–30°N, 125°–180°E and 35°–50°N, 125°–180°E. Positive WNPSSTI values indicate anomalously warm conditions in the south relative to the north. The observational index is derived from ERA5, while the NGCM-FF and SEAS5 analyses use the same ensemble-mean index.

## Data availability

ERA5 pressure-level data and single-level data are available at https://doi.org/10.24381/cds.bd0915c6 and https://doi.org/10.24381/cds.adbb2d47, respectively. GPCP precipitation observations can be obtained from https://www.psl.noaa.gov/data/gridded/data.gpcp.html. The following SEAS5 seasonal forecast products were used: monthly statistics on pressure levels (https://doi.org/10.24381/cds.0b79e7c5), monthly statistics on single levels (https://doi.org/10.24381/cds.68dd14c3), daily and subdaily data on pressure levels (https://doi.org/10.24381/cds.50ed0a73), daily and subdaily data on single levels (https://doi.org/10.24381/cds.181d637e).

## Code availability

The scripts for creating boundary conditions, running NeuralGCM, and processing forecasts are available in a GitHub repository at: https://github.com/CW3E/NeuralGCM-Seasonal-Prediction.

## Acknowledgments

This research was funded by the California Department of Water Resources Atmospheric River Program Phase V (Grant 4600015671).

## Author contributions

Y.N. conceived the idea of the study, generated the NeuralGCM hindcasts, conducted the analysis, and wrote the first draft of the manuscript. A.S., D.W.-P., M.D., and L.D.M. contributed to the discussion and the review of the manuscript.

## Competing interests

The authors declare no competing interests.

## References

1 Mariotti, A., Ruti, P. M. & Rixen, M. Progress in subseasonal to seasonal prediction through a joint weather and climate community effort. *npj Clim. Atmos. Sci.* **1**, 4 (2018).

2 Merryfield, W. J. *et al.* Current and emerging developments in subseasonal to decadal prediction. *Bull. Amer. Meteor. Soc.* **101**, E869–E896 (2020).

3 Johnson, S. J. *et al.* SEAS5: the new ECMWF seasonal forecast system. *Geosci. Model. Dev.* **12**, 1087–1117 (2019).

4 Kirtman, B. P. *et al.* The North American multimodel ensemble: phase-1 seasonal-to-interannual prediction; phase-2 toward developing intraseasonal prediction. *Bull. Amer. Meteor. Soc.* **95**, 585–601 (2014).

5 Becker, E. J., Kirtman, B. P., L’Heureux, M., Muñoz, Á. G. & Pegion, K. A decade of the North American Multimodel Ensemble (NMME): Research, application, and future directions. *Bull. Amer. Meteor. Soc.* **103**, E973–E995 (2022).

6 DeFlorio, M. J. *et al.* From California’s extreme drought to major flooding: Evaluating and synthesizing experimental seasonal and subseasonal forecasts of landfalling atmospheric rivers and extreme precipitation during winter 2022/23. *Bull. Amer. Meteor. Soc.* **105**, E84–E104 (2024).

7 Dettinger, M. D., Ralph, F. M., Das, T., Neiman, P. J. & Cayan, D. R. Atmospheric rivers, floods and the water resources of California. *Water* **3**, 445–478 (2011).

8 Wahl, E. R., Zorita, E., Trouet, V. & Taylor, A. H. Jet stream dynamics, hydroclimate, and fire in California from 1600 CE to present. *Proceedings of the National Academy of Sciences* **116**, 5393–5398 (2019).

9 Jiang, X., Waliser, D. E., Gibson, P. B., Chen, G. & Guan, W. Why seasonal prediction of California winter precipitation is challenging. *Bull. Amer. Meteor. Soc.* **103**, E2688–E2700 (2022).

10 Luna-Niño, R. *et al.* Heresy in ENSO teleconnections: atmospheric rivers as disruptors of canonical seasonal precipitation anomalies in the Southwestern US. *Clim. Dyn.* **63**, 115 (2025).

11 Bi, K. *et al.* Accurate medium-range global weather forecasting with 3D neural networks. *Nature* **619**, 533–538 (2023).

12 Lam, R. *et al.* Learning skillful medium-range global weather forecasting. *Science* **382**, 1416–1421 (2023).

13 Price, I. *et al.* Probabilistic weather forecasting with machine learning. *Nature* **637**, 84–90 (2025).

14 Watson-Parris, D. Machine learning for weather and climate are worlds apart. *Philosophical transactions. Series A, Mathematical, physical, and engineering sciences* **379**, 20200098 (2021).

15 Watt-Meyer, O. *et al.* ACE2: accurately learning subseasonal to decadal atmospheric variability and forced responses. *npj Clim. Atmos. Sci.* **8**, 205 (2025).

16 Kochkov, D. *et al.* Neural general circulation models for weather and climate. *Nature* **632**, 1060–1066 (2024).

17 Kent, C. *et al.* Skilful global seasonal predictions from a machine learning weather model trained on reanalysis data. *npj Clim. Atmos. Sci.* **8**, 314 (2025).

18 Zhang, G., Rao, M., Yuval, J. & Zhao, M. Advancing seasonal prediction of tropical cyclone activity with a hybrid AI-physics climate model. *Environ. Res. Lett.* **20**, 094031 (2025).

19 Antonio, B., Strommen, K. & Christensen, H. M. Seasonal forecasting using the GenCast probabilistic machine learning model. *Clim. Dyn.* **64**, 148 (2026).

20 Goddard, L. & Mason, S. Sensitivity of seasonal climate forecasts to persisted SST anomalies. *Clim. Dyn.* **19**, 619–632 (2002).

21 Sengupta, A. *et al.* Role of evolving sea surface temperature modes of variability in improving seasonal precipitation forecasts. *Commun. Earth Environ.* **6**, 256 (2025).

22 Stevens, A. *et al.* Graph-guided regularized regression of Pacific Ocean climate variables to increase predictive skill of southwestern US winter precipitation. *J. Clim.* **34**, 737–754 (2021).

23 Schubert, S. D. *et al.* Insights into the causes and predictability of the 2022/23 California flooding. *J. Clim.* **37**, 3613–3629 (2024).

24 Wallace, J. M. & Gutzler, D. S. Teleconnections in the geopotential height field during the Northern Hemisphere winter. *Mon. Weather Rev.* **109**, 784–812 (1981).

25 Ding, Q. & Wang, H. Influences of large-scale circulation and atmospheric rivers on US winter precipitation beyond ENSO. *J. Clim.* **37**, 4577–4593 (2024).

26 Lee, J. *et al.* Evolving winter atmospheric teleconnection patterns and their potential triggers across western North America. *npj Clim. Atmos. Sci.* **7**, 63 (2024).

27 Peings, Y., Dong, C. & Magnusdottir, G. How do model biases affect large-scale teleconnections that control Southwest US precipitation? Part II: seasonal models. *J. Clim.* **38**, 423–444 (2025).

28 Zhang, Y. *et al.* Winter Precipitation Predictions in the Contiguous United States: Challenges for Two Seasonal Forecast Models, SEAS5 and CFSv2. *J. Clim.* **38**, 4957–4974 (2025).

29 Kosaka, Y. & Nakamura, H. Structure and dynamics of the summertime Pacific-Japan teleconnection pattern. *Q. J. Roy. Meteor. Soc.* **132**, 2009–2030 (2006).

30 Immerzeel, W. W. *et al.* Importance and vulnerability of the world’s water towers. *Nature* **577**, 364–369 (2020).

31 Yao, T. *et al.* The imbalance of the Asian water tower. *Nature Reviews Earth & Environment* **3**, 618–632 (2022).

32 Ma, J. *et al.* Skillful seasonal forecasting of spatiotemporal rainfall anomalies over High Mountain Asia. *Geophys. Res. Lett.* **52**, e2025GL117001 (2025).

33 Sun, J. *et al.* Why has the inner Tibetan Plateau become wetter since the mid-1990s? *J. Clim.* **33**, 8507–8522 (2020).

34 Nie, Y. & Sun, J. Causes of interannual variability of summer precipitation intraseasonal oscillation intensity over Southwest China. *J. Clim.* **35**, 3705–3723 (2022).

35 Nie, Y., Sun, J. & Ma, J. Seasonal prediction of summer extreme precipitation frequencies over Southwest China based on machine learning. *Atmos. Res.* **294**, 106947 (2023).

36 Jiang, X., Cai, F., Li, Z., Wang, Z. & Zhang, T. The westerly winds control the zonal migration of rainy season over the Tibetan Plateau. *Commun. Earth Environ.* **4**, 363 (2023).

37 Jiang, J. *et al.* Precipitation regime changes in High Mountain Asia driven by cleaner air. *Nature* **623**, 544–549 (2023).

38 Fang, J. & Yang, X.-Q. Structure and dynamics of decadal anomalies in the wintertime midlatitude North Pacific ocean–atmosphere system. *Clim. Dyn.* **47**, 1989–2007 (2016).

39 Chen, L., Fang, J. & Yang, X.-Q. Midlatitude unstable air-sea interaction with atmospheric transient eddy dynamical forcing in an analytical coupled model. *Clim. Dyn.* **55**, 2557–2577 (2020).

40 Barsugli, J. J. & Battisti, D. S. The basic effects of atmosphere–ocean thermal coupling on midlatitude variability. *J. Atmos. Sci.* **55**, 477–493 (1998).

41 Alexander, M. A. *et al.* The atmospheric bridge: The influence of ENSO teleconnections on air–sea interaction over the global oceans. *J. Clim.* **15**, 2205–2231 (2002).

42 Wang, B. *et al.* Fundamental challenge in simulation and prediction of summer monsoon rainfall. *Geophys. Res. Lett.* **32** (2005).

43 Clark, S. K. *et al.* ACE2-SOM: Coupling an ML atmospheric emulator to a slab ocean and learning the sensitivity of climate to changed CO2. *Journal of Geophysical Research: Machine Learning and Computation* **2**, e2024JH000575 (2025).

44 Antonio, B., Strommen, K., Ortega, P. & Christensen, H. M. ACE2-NEMO: Coupling an ML atmospheric emulator to a full-depth dynamical ocean model. *arXiv preprint arXiv:2603.28704* (2026).

45 Cresswell-Clay, N. *et al.* A deep learning earth system model for efficient simulation of the observed climate. *AGU Advances* **6**, e2025AV001706 (2025).

46 Zhou, C. *et al.* A machine learning model for skillful climate system prediction. Preprint at https://doi.org/10.48550/arXiv.2505.06269 (2025).

47 Adler, R. F. *et al.* The Global Precipitation Climatology Project (GPCP) monthly analysis (new version 2.3) and a review of 2017 global precipitation. *Atmos.* **9**, 138 (2018).

48 Hersbach, H. *et al.* The ERA5 global reanalysis. *Q. J. Roy. Meteor. Soc.* **146**, 1999–2049 (2020).

49 Yuval, J., Langmore, I., Kochkov, D. & Hoyer, S. Neural general circulation models for modeling precipitation. *Sci. Adv.* **12**, eadv6891 (2026).

50 Peings, Y. *et al.* Subseasonal forecasting and MJO teleconnections in machine learning weather prediction models. *J. Geophys. Res. Atmos.* **131**, e2025JD044910 (2026).

51 Chen, Z. *et al.* Hierarchical testing of a hybrid machine learning-physics global atmosphere model. *AGU Advances* **7**, e2025AV002075 (2026).

52 Duchon, C. E. Lanczos filtering in one and two dimensions. *Journal of Applied Meteorology (1962-1982)*, 1016–1022 (1979).

53 Hoskins, B. J., James, I. N. & White, G. H. The Shape, Propagation and Mean-Flow Interaction of Large-Scale Weather Systems. *J. Atmos. Sci.* **40**, 1595–1612 (1983).

54 Trenberth, K. E. An assessment of the impact of transient eddies on the zonal flow during a blocking episode using localized Eliassen–Palm flux diagnostics. *J. Atmos. Sci.* **43**, 2070–2087 (1986).

55 Lau, N. C. Variability of the observed midlatitude storm tracks in relation to low-frequency changes in the circulation pattern. *J. Atmos. Sci.* **45**, 2718–2743 (1988).

56 Jiménez-Esteve, B. & Domeisen, D. I. The tropospheric pathway of the ENSO–North Atlantic teleconnection. *J. Clim.* **31**, 4563–4584 (2018).

# Supplementary information

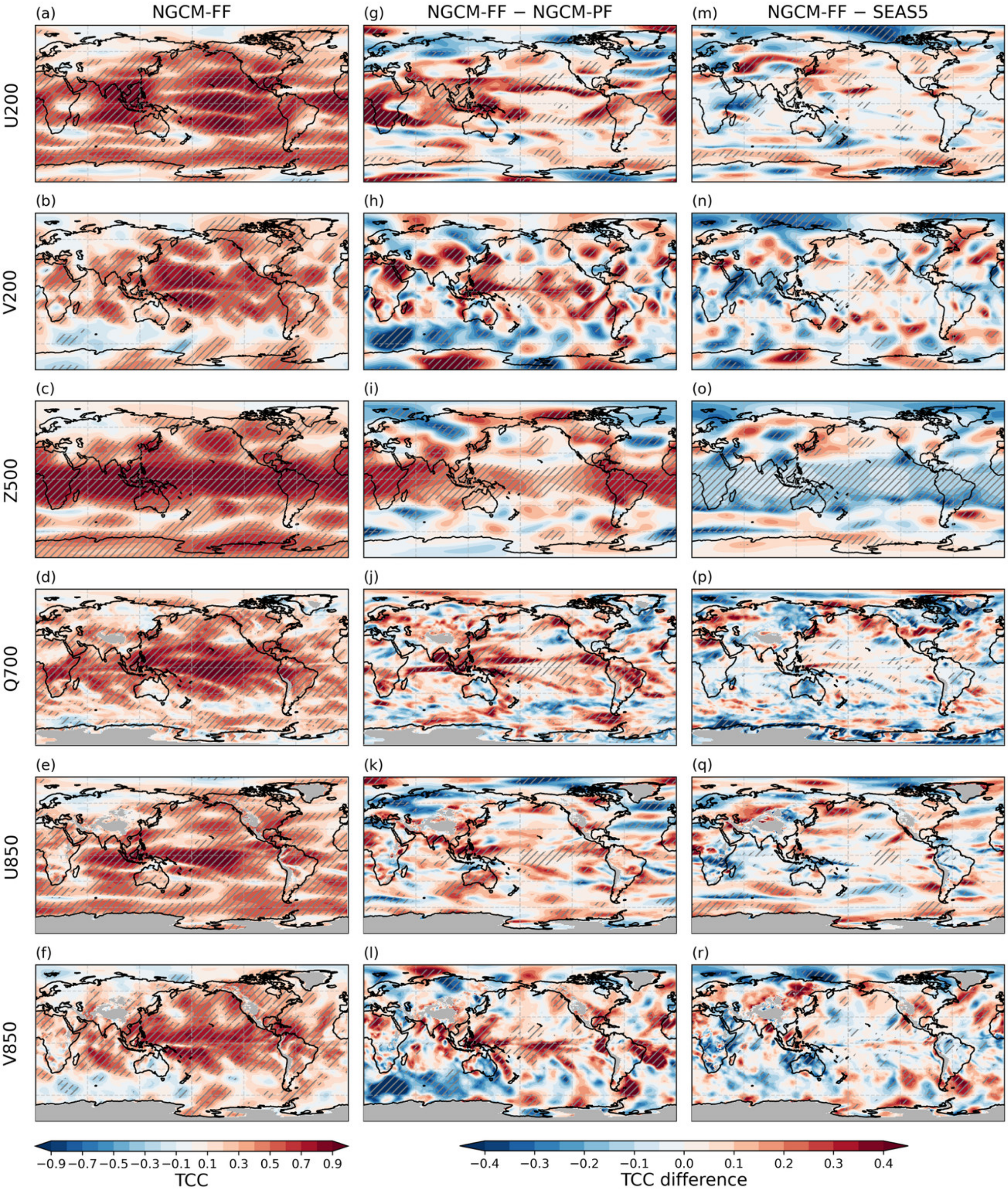

**Fig. S1. Correlation skill for detrended boreal winter (DJF) atmospheric circulation anomalies.** Temporal correlation coefficients (TCC) between the ensemble mean of predicted DJF seasonal anomalies from NGCM-FF and ERA5 for **a** U200, **b** V200, **c** Z500, **d** Q700, **e** U850, and **f** V850 during 1981–2024. **g-l** As in a-f, but for the difference in TCC between NGCM-FF and NGCM-PF. **m-r** As in g-l, but between NGCM-FF and SEAS5. Hatched areas are significant at the 90% confidence level. Gray shading masks regions where the pressure level is below the surface. The linear trends are removed before evolution.

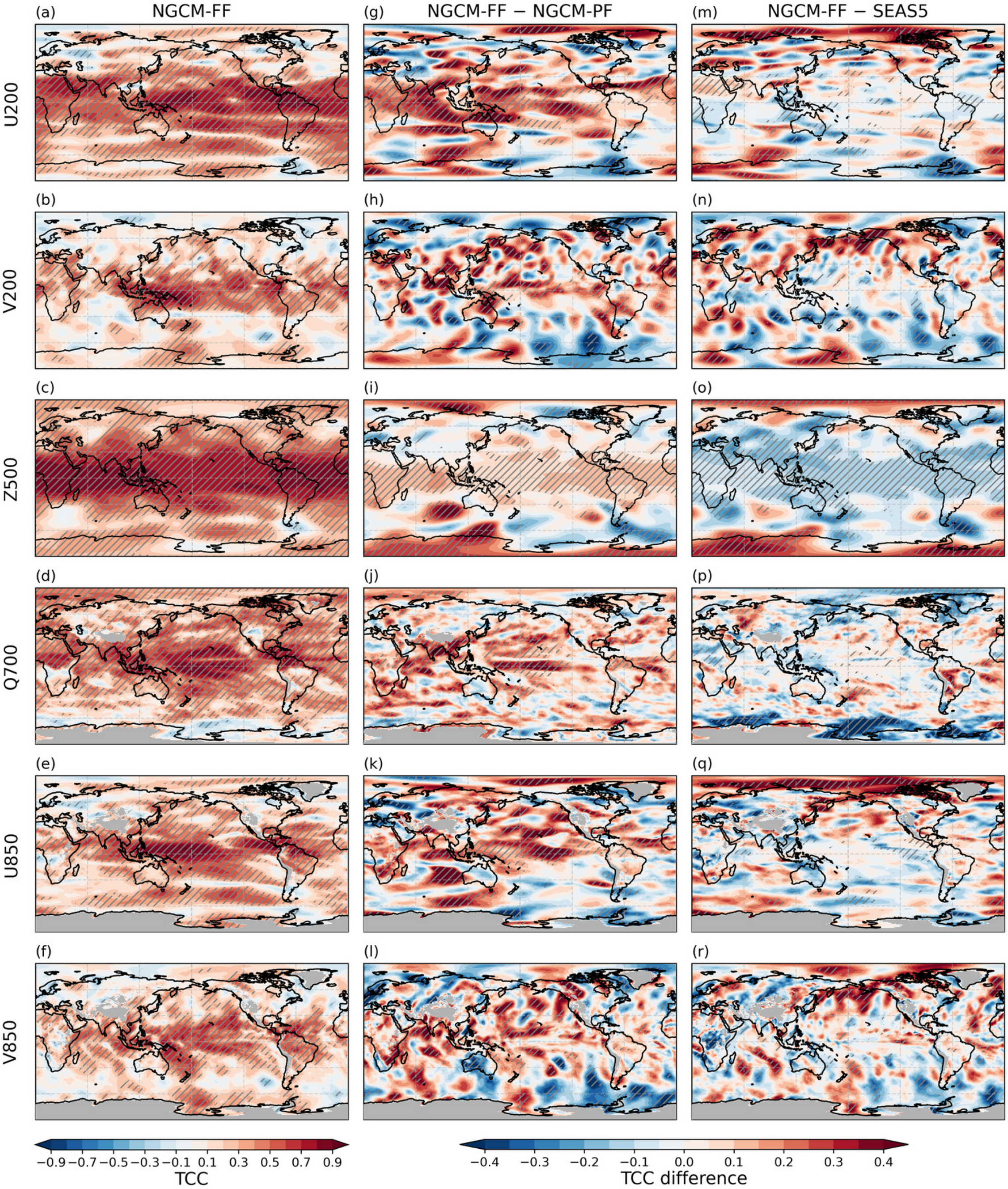

**Fig. S2. Correlation skill for boreal summer (JJA) atmospheric circulation anomalies from NGCM-FF, NGCM-PF, and SEAS5.** Temporal correlation coefficients (TCC) between the ensemble mean of predicted JJA seasonal anomalies from NGCM-FF and ERA5 for **a** U200, **b** V200, **c** Z500, **d** Q700, **e** U850, and **f** V850 during 1981–2024. **g-l** As in a-f, but for the difference in TCC between NGCM-FF and NGCM-PF. **m-r** As in g-l, but between NGCM-FF and SEAS5. Hatched areas are significant at the 90% confidence level. Gray shading masks regions where the pressure level is below the surface.

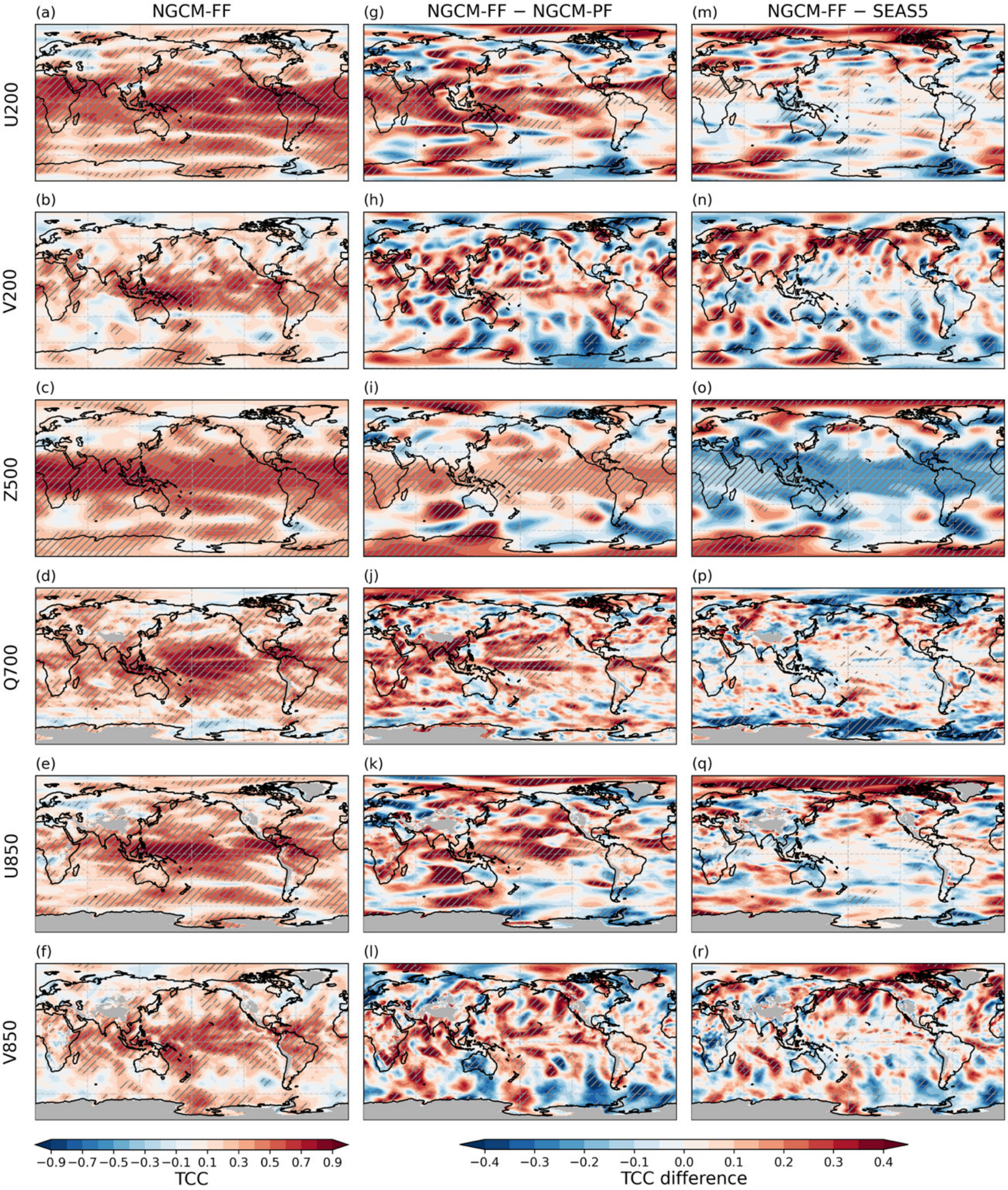

**Fig. S3. Correlation skill for detrended boreal summer (JJA) atmospheric circulation anomalies.** As in Fig. S2, but the linear trends are removed before evolution.

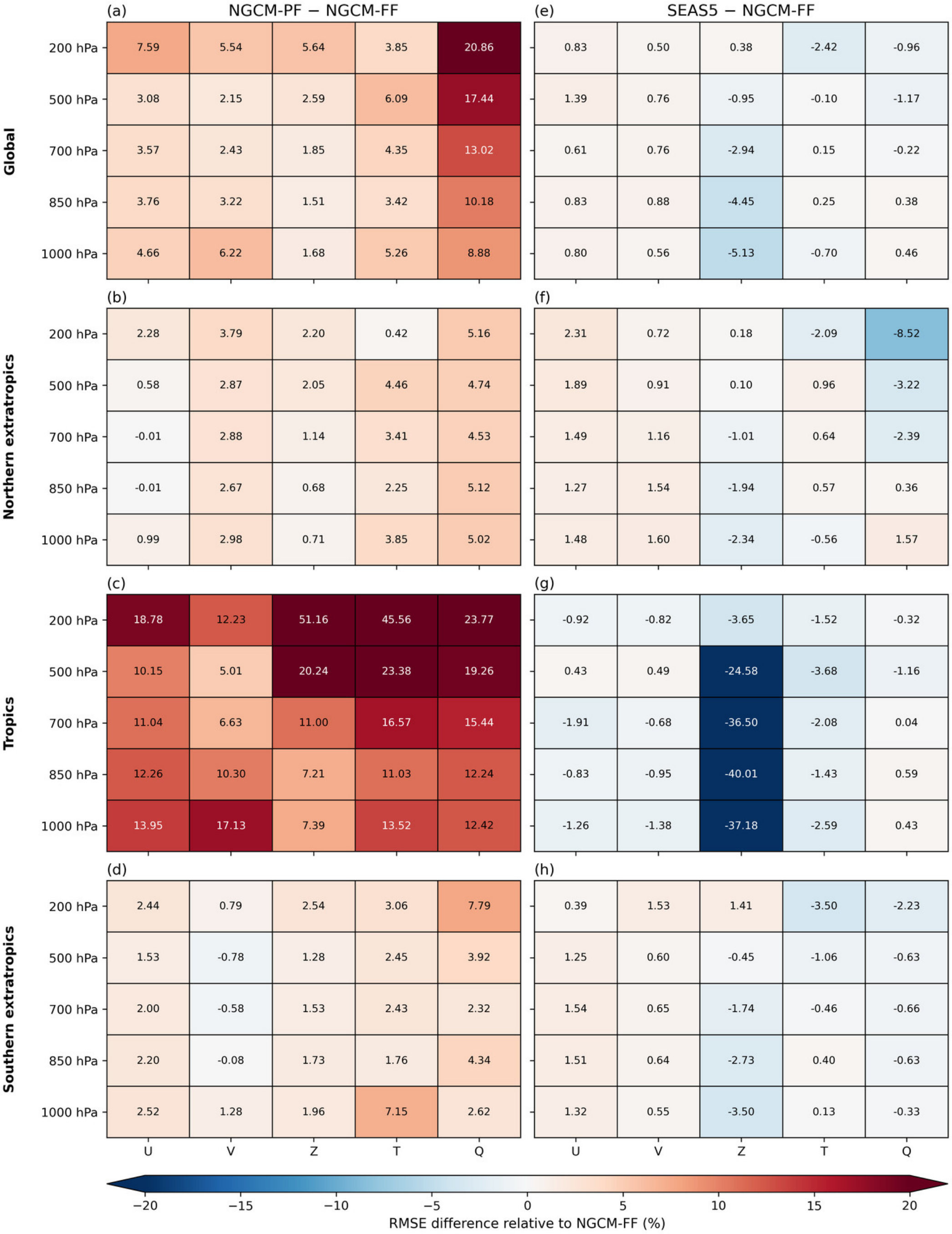

**Fig. S4. Relative differences in the RMSE of boreal winter (DJF) atmospheric circulation ensemble mean anomalies.** Rows show area-weighted results for the global domain, northern extratropics (25°–90°N), tropics (25°S–25°N), and southern extratropics (25°–90°S). **a-d** compare NGCM-PF with NGCM-FF, while **e-h** compare SEAS5 with NGCM-FF. Heatmap columns represent zonal wind (U), meridional wind (V), geopotential (Z), temperature (T), and specific humidity (Q), and rows represent five pressure levels. Values are percentage differences relative to NGCM-FF. Positive (red) values indicate larger RMSE than NGCM-FF, whereas negative (blue) values indicate smaller RMSE.

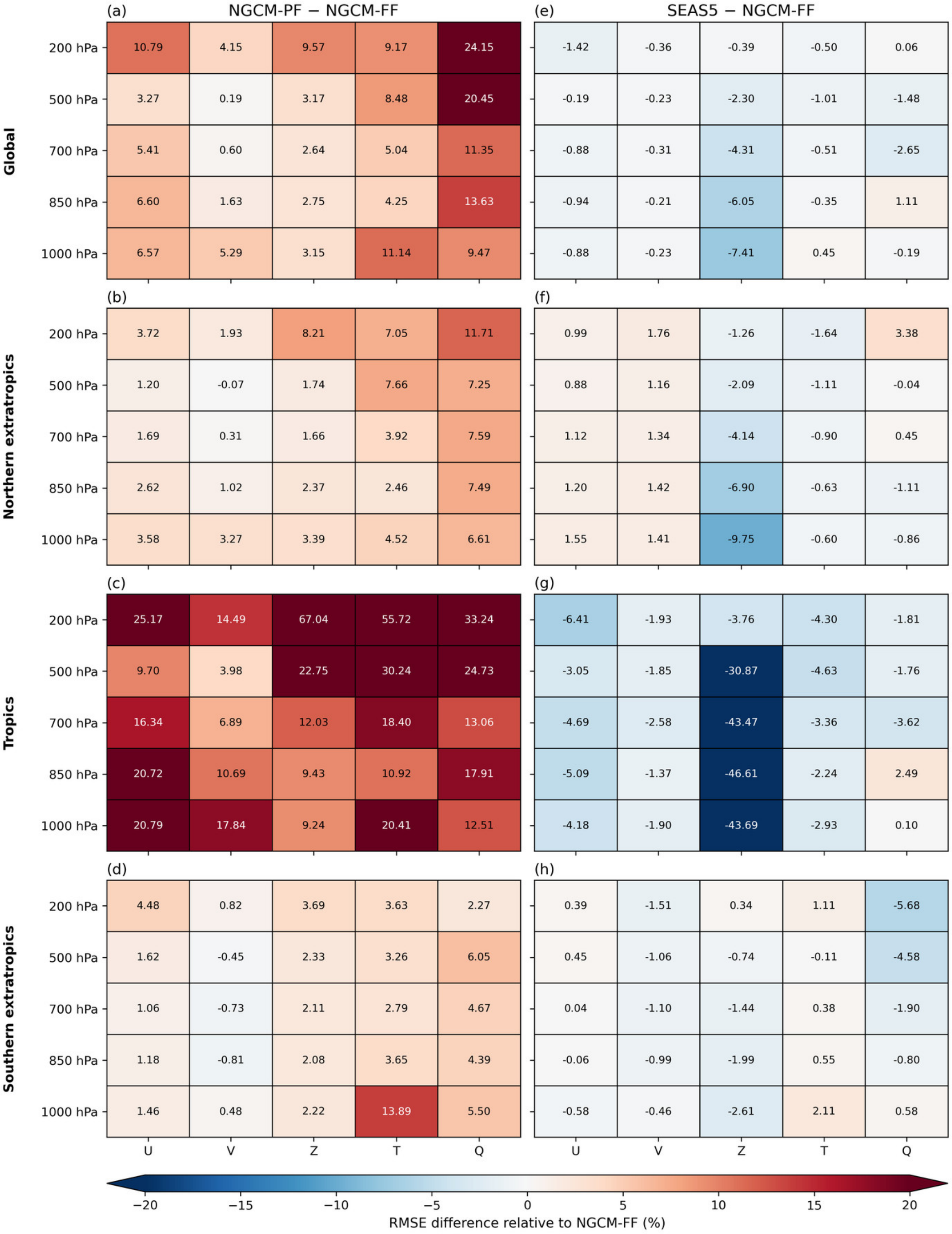

**Fig. S5. Relative differences in the RMSE of boreal summer (JJA) atmospheric circulation ensemble mean anomalies.** As in Fig. S4, but for JJA.

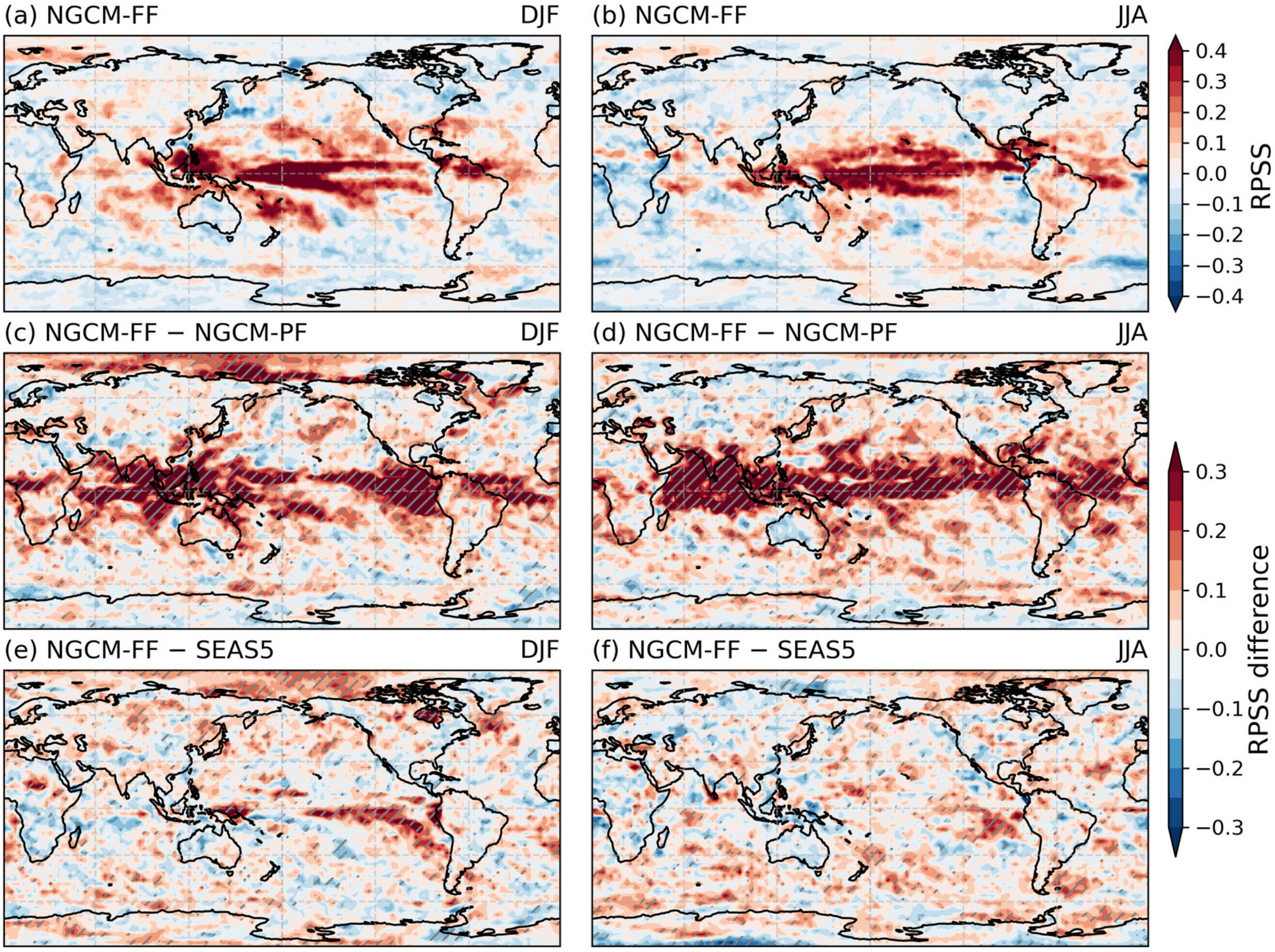

**Fig. S6. Ranked probability skill score (RPSS) for precipitation anomalies. a** RPSS between the predicted boreal winter (DJF) seasonal anomalies from NGCM-FF and GPCP during 1981–2024. **c, e** As in a, but for the difference in RPSS between NGCM-FF and NGCM-PF, and between NGCM-FF and SEAS5, respectively. **b, d, f** As in a, c, e, but for boreal summer (JJA). Hatched areas are significant at the 90% confidence level.

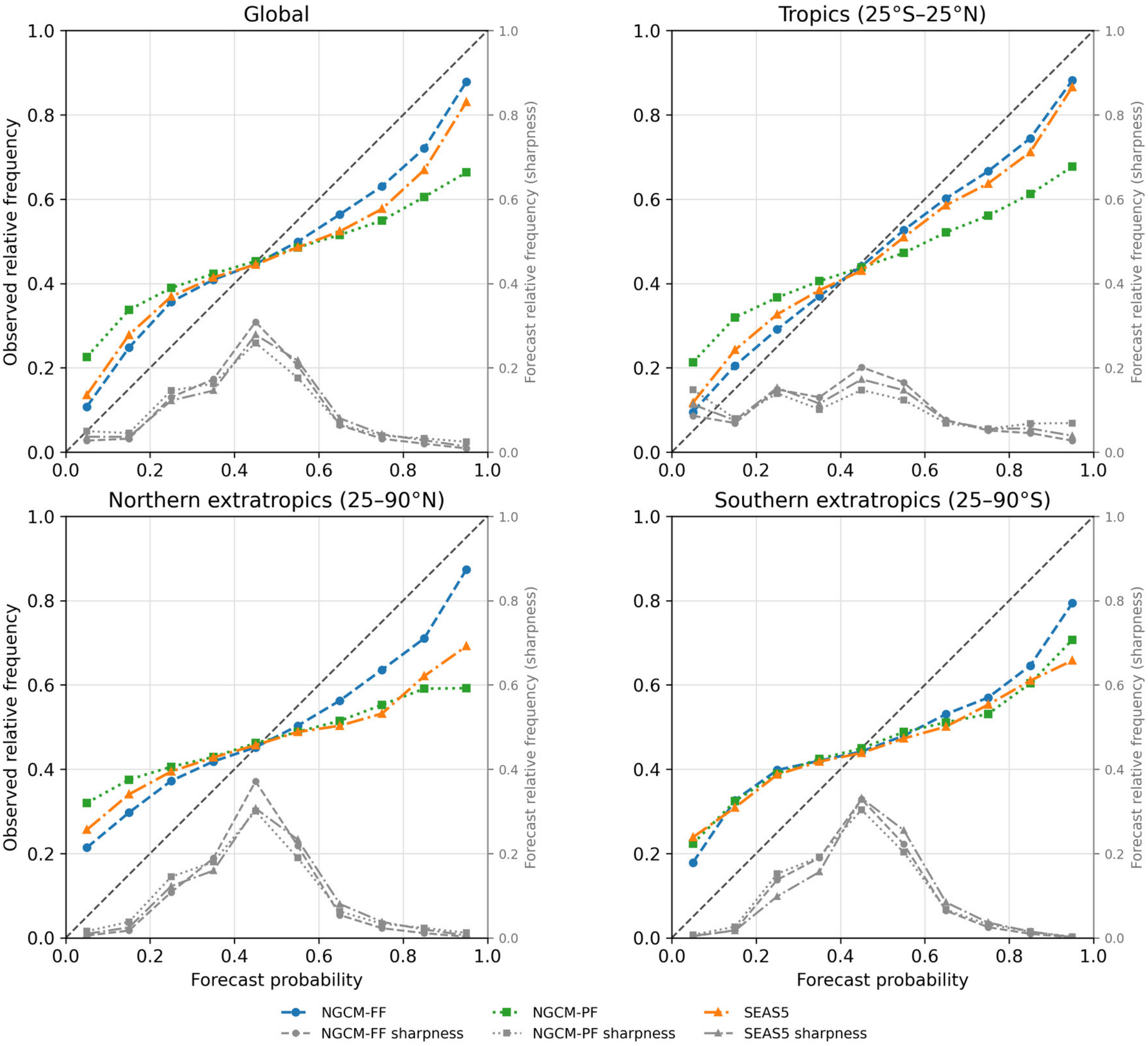

**Fig. S7. Reliability diagrams for boreal winter (DJF) precipitation anomalies.** Reliability diagrams for the probability of positive seasonal precipitation anomalies ($>0$ mm $day^{-1}$) from NGCM-FF, NGCM-PF, and SEAS5 over the globe, tropics (25°S–25°N), northern extratropics (25°–90°N), and southern extratropics (25°–90°S). Forecast probabilities are calculated as the fraction of ensemble members predicting a positive anomaly and grouped into 10 equally spaced probability bins. The observed relative frequency in each bin is calculated by pooling samples across years and grid points within each region. The dashed diagonal denotes perfect reliability. Gray curves show forecast relative frequency, or sharpness (right axis). For both curve types, NGCM-FF uses circles and dashed lines, NGCM-PF uses squares and dotted lines, and SEAS5 uses triangles and dash-dotted lines.

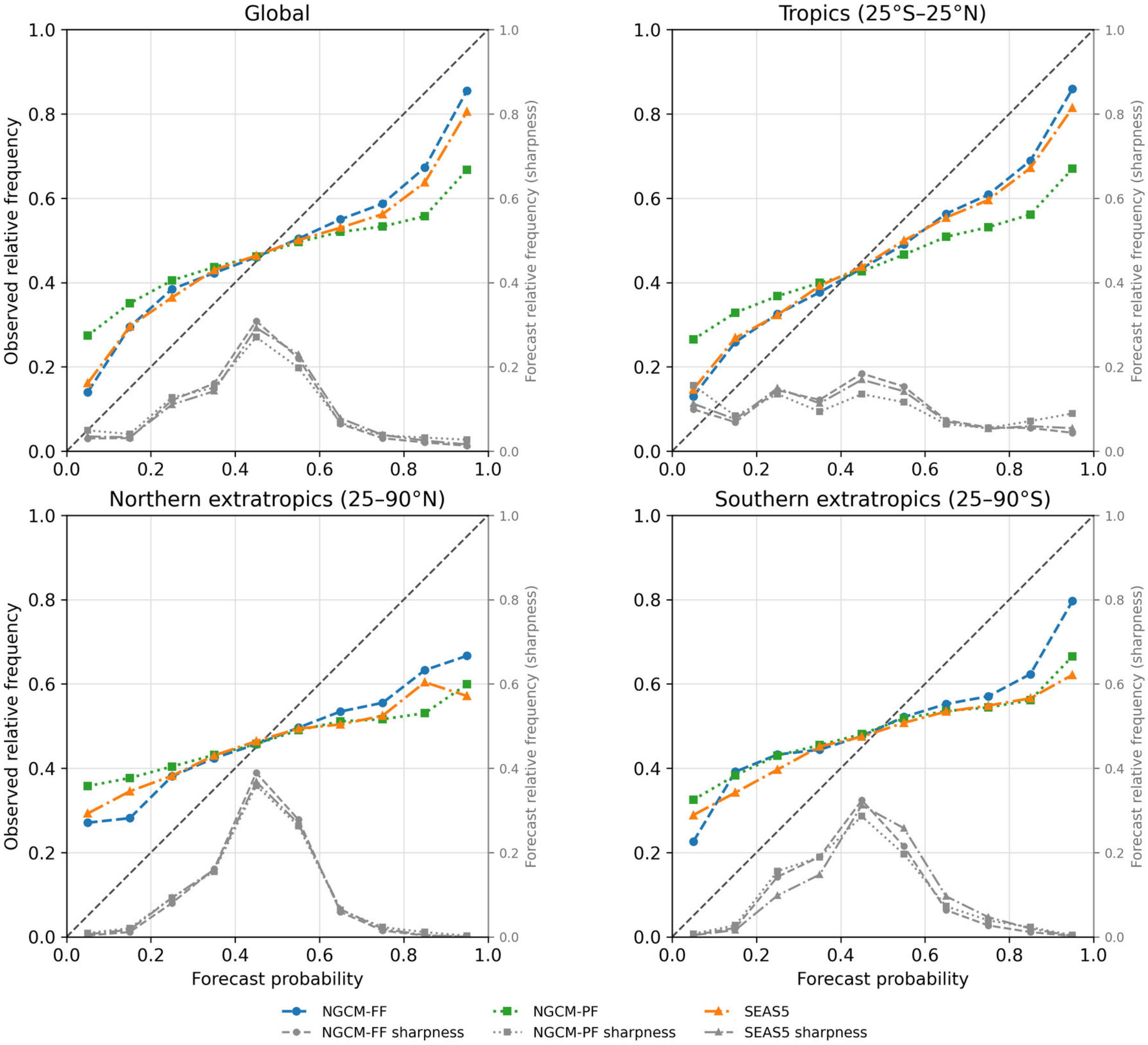

**Fig. S8. Reliability diagrams for boreal summer (JJA) precipitation anomalies.** As in Fig. S6, but for JJA.

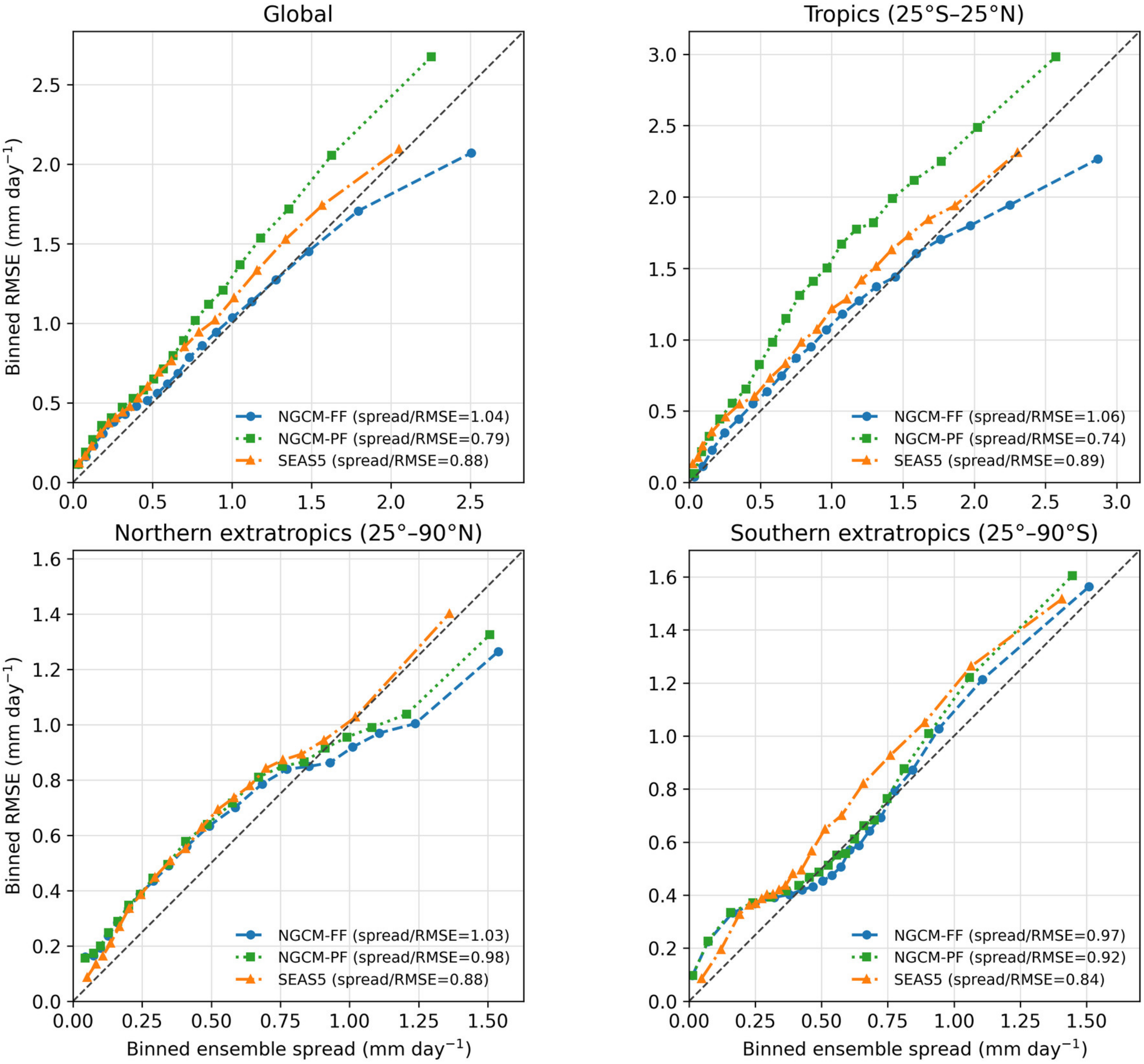

**Fig. S9. Spread-error relationships for boreal summer (JJA) precipitation anomalies.** Spread-error relationships for seasonal precipitation anomalies (mm day$^{-1}$) from NGCM-FF, NGCM-PF, and SEAS5 over the globe, tropics (25°S–25°N), northern extratropics (25°–90°N), and southern extratropics (25°–90°S). NGCM-FF uses circles and dashed lines, NGCM-PF uses squares and dotted lines, and SEAS5 uses triangles and dash-dotted lines.

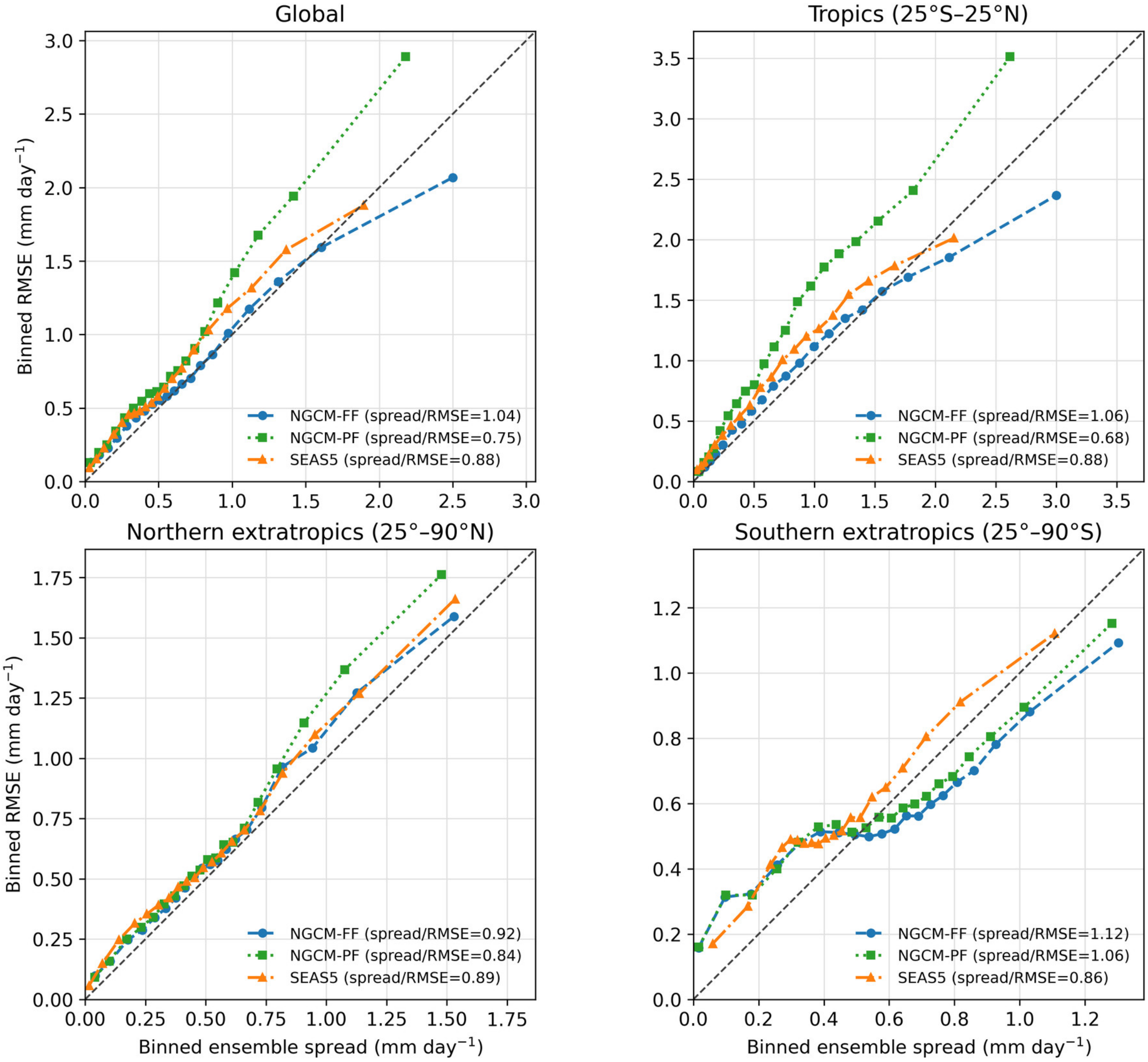

**Fig. S10. Spread-error relationships for boreal summer (JJA) precipitation anomalies.** As in Fig. S9, but for JJA.

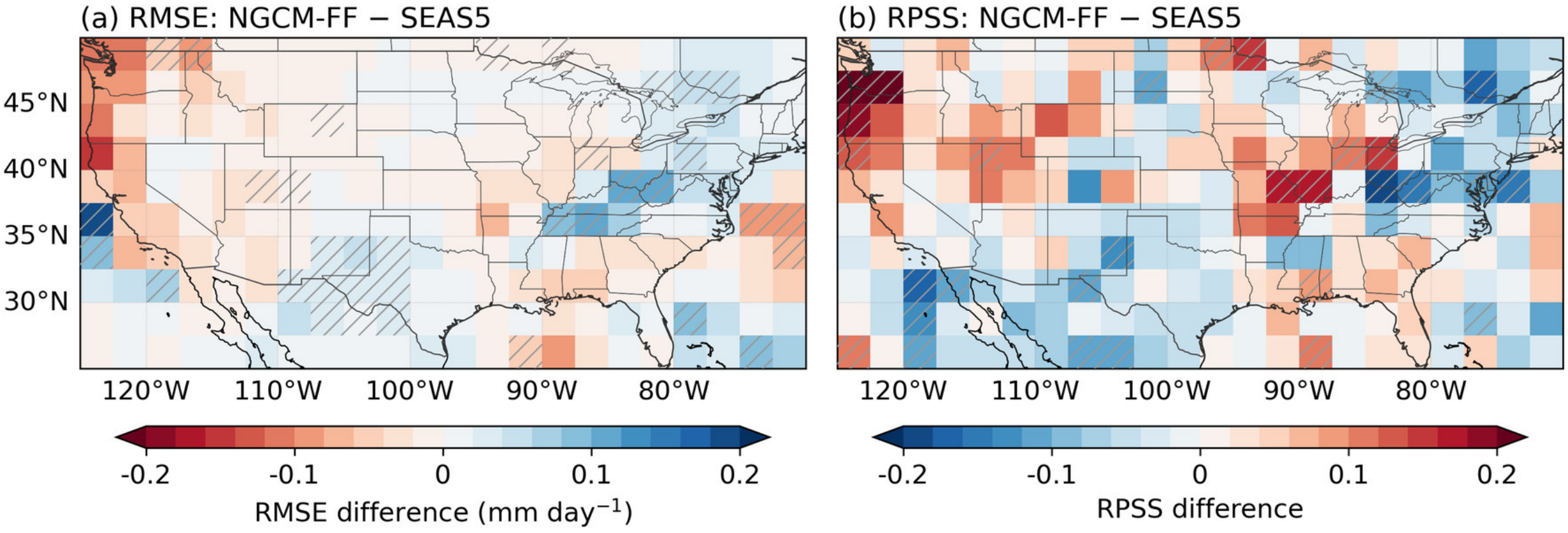

**Fig. S11. Differences in boreal winter (DJF) precipitation forecast skill between NGCM-FF and SEAS5 over the United States.** Panels show NGCM-FF minus SEAS5 for **a** ensemble mean-based root mean square error (RMSE; mm day$^{-1}$) and **b** ranked probability skill score (RPSS), evaluated against GPCP. Hatches denote differences significant at the bootstrap 90% confidence level.

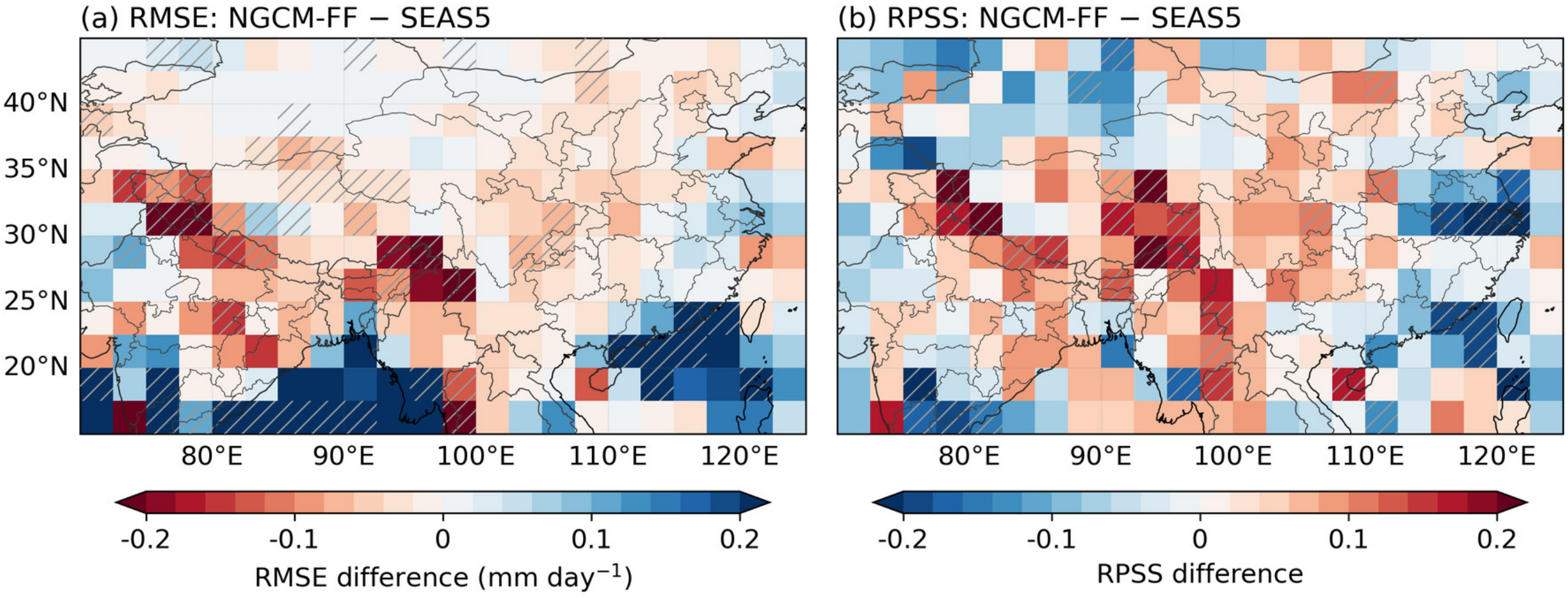

**Fig. S12. Differences in boreal summer (JJA) precipitation forecast skill between NGCM-FF and SEAS5 over the Tibetan Plateau and surrounding regions (TPSR).** As in Fig. S11, but for JJA TPSR precipitation.

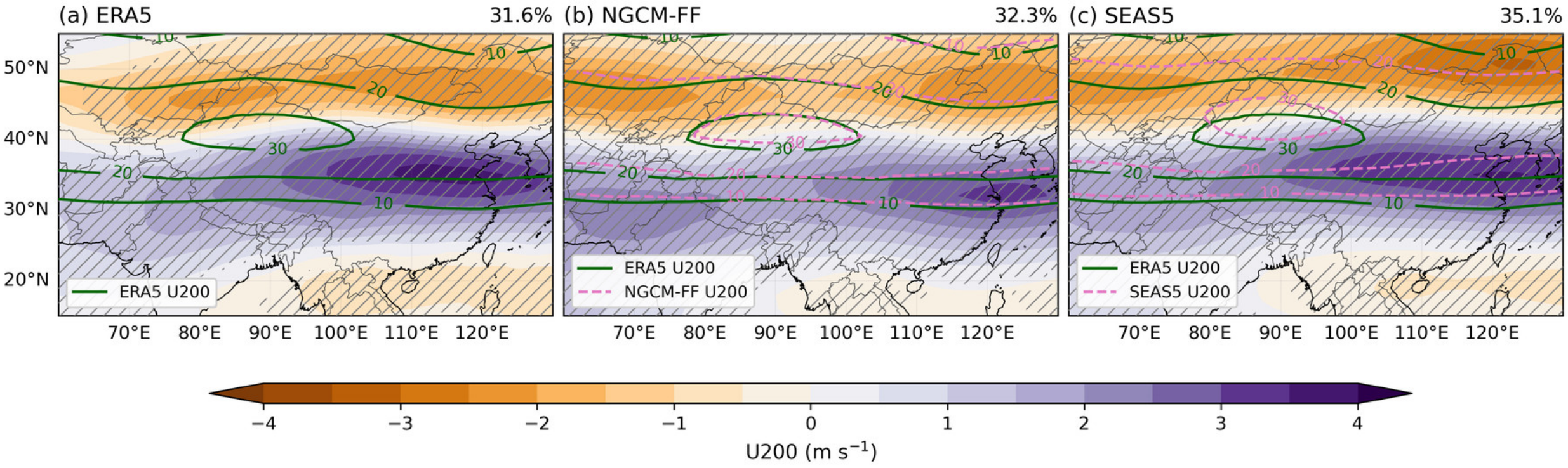

**Fig. S13. The first leading mode of 200-hPa zonal wind (U200) over East Asia in boreal summer (JJA).** U200 anomalies (m $s^{-1}$) regressed on each system’s own standardized first principal component (PC1), for **a** ERA5, **b** NGCM-FF, and **c** SEAS5, respectively. Empirical orthogonal functions (EOFs) are independently fitted to linearly detrended anomalies over 60–130°E, 15–55°N. Percentages give the explained variance. Solid green contours show ERA5 JJA U200 climatology (10, 20, 25, and 30 m $s^{-1}$); dashed pink contours show the corresponding forecast climatology.

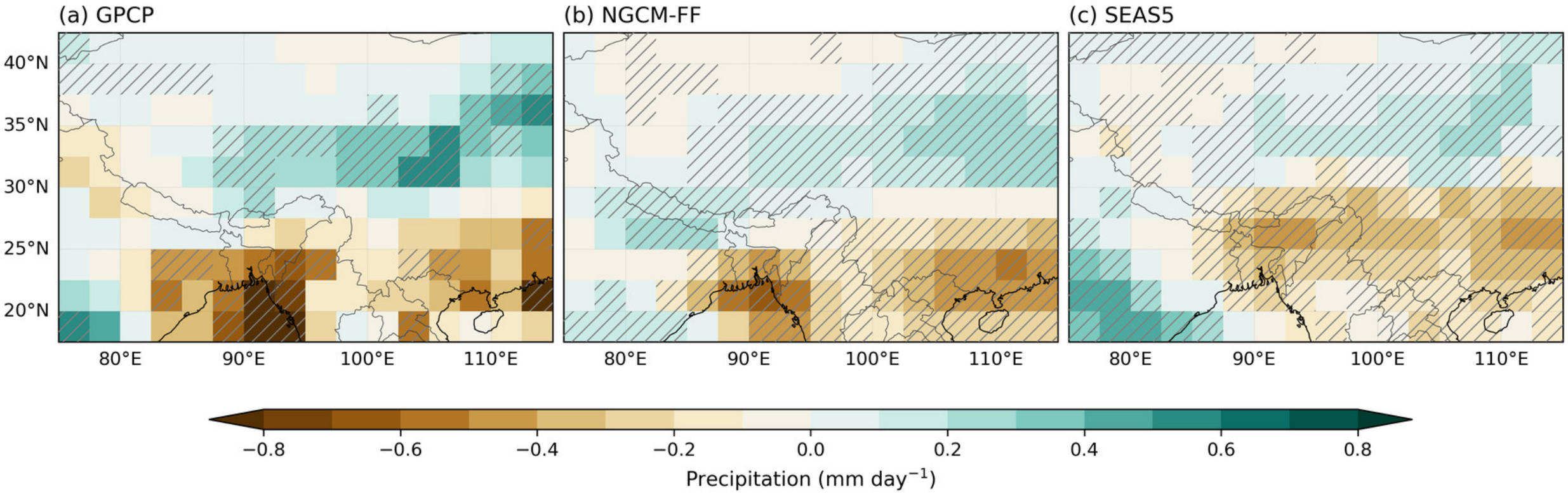

**Fig. S14. Boreal summer (JJA) precipitation regressed on each system’s own second mode of 200-hPa zonal wind (U200) over East Asia.** **a** GPCP and **b-c** forecasted precipitation (mm day$^{-1}$) regressed on each system’s own standardized second principal component (PC2) of 200-hPa zonal wind (U200), for ERA5, NGCM-FF, and SEAS5, respectively. The U200 EOFs are fitted over 60–130°E, 15–55°N. Hatched areas are significant at the 95% confidence level.

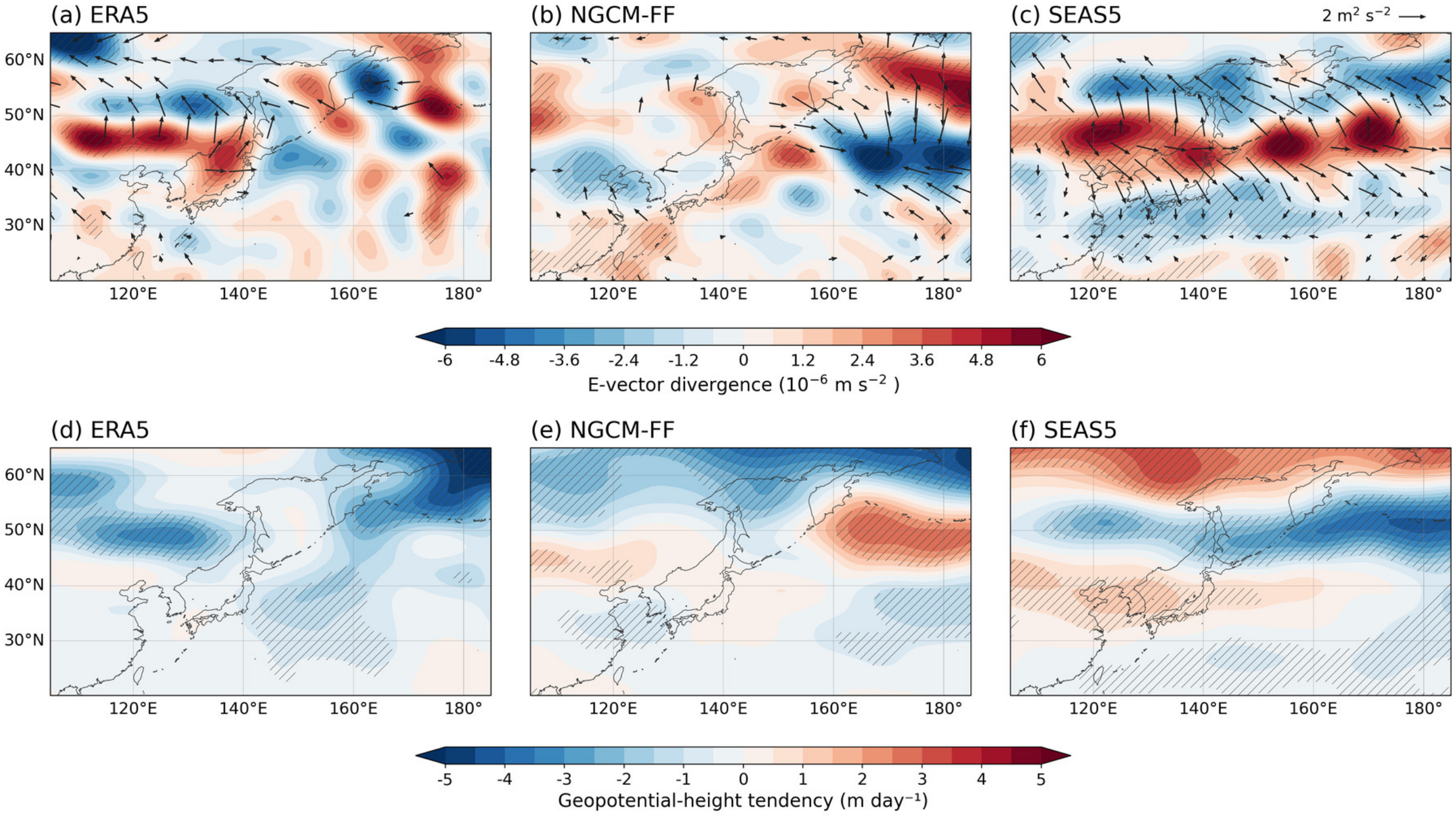

**Fig. S15. Transient-eddy diagnostics at 300 hPa regressed on the second mode of 200-hPa zonal wind (U200) over East Asia in boreal summer (JJA)**. Columns show **a, d** ERA5, **b, e** NGCM-FF, and **c, f** SEAS5. The first row shows E-vector divergence (shading; $10^{-6}$ m $s^{-2}$) and the horizontal E-vector components (vectors; $m^2$ $s^{-2}$). The second row shows the geopotential-height tendency (m $day^{-1}$) associated with horizontal transient-eddy relative-vorticity-flux convergence. Diagnostics use 2–8-day bandpass-filtered winds. Forecast diagnostics are first calculated for each member, and then ensemble means are computed. Regressions are based on ensemble-mean PCs and diagnostics. Hatched areas are significant at the 90% confidence level. E-vectors are displayed only where either the zonal or meridional component is significant at the 90% confidence level.

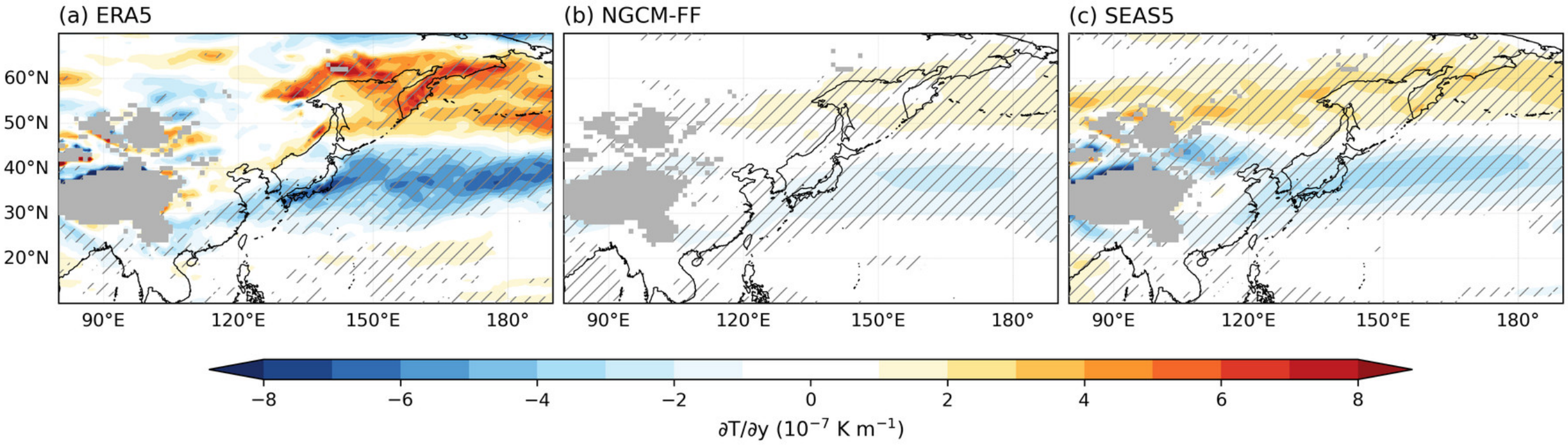

**Fig. S16. Boreal summer (JJA) 850-hPa meridional temperature-gradient response to the western North Pacific sea surface temperature dipole index (WNPSSTI).** Meridional temperature gradient ($\partial T/\partial y$; $10^{-7}$ K $m^{-1}$) at 850 hPa regressed on the standardized WNPSSTI. Hatched areas are significant at the 90% confidence level. Gray shading masks regions where the pressure level is below the surface.

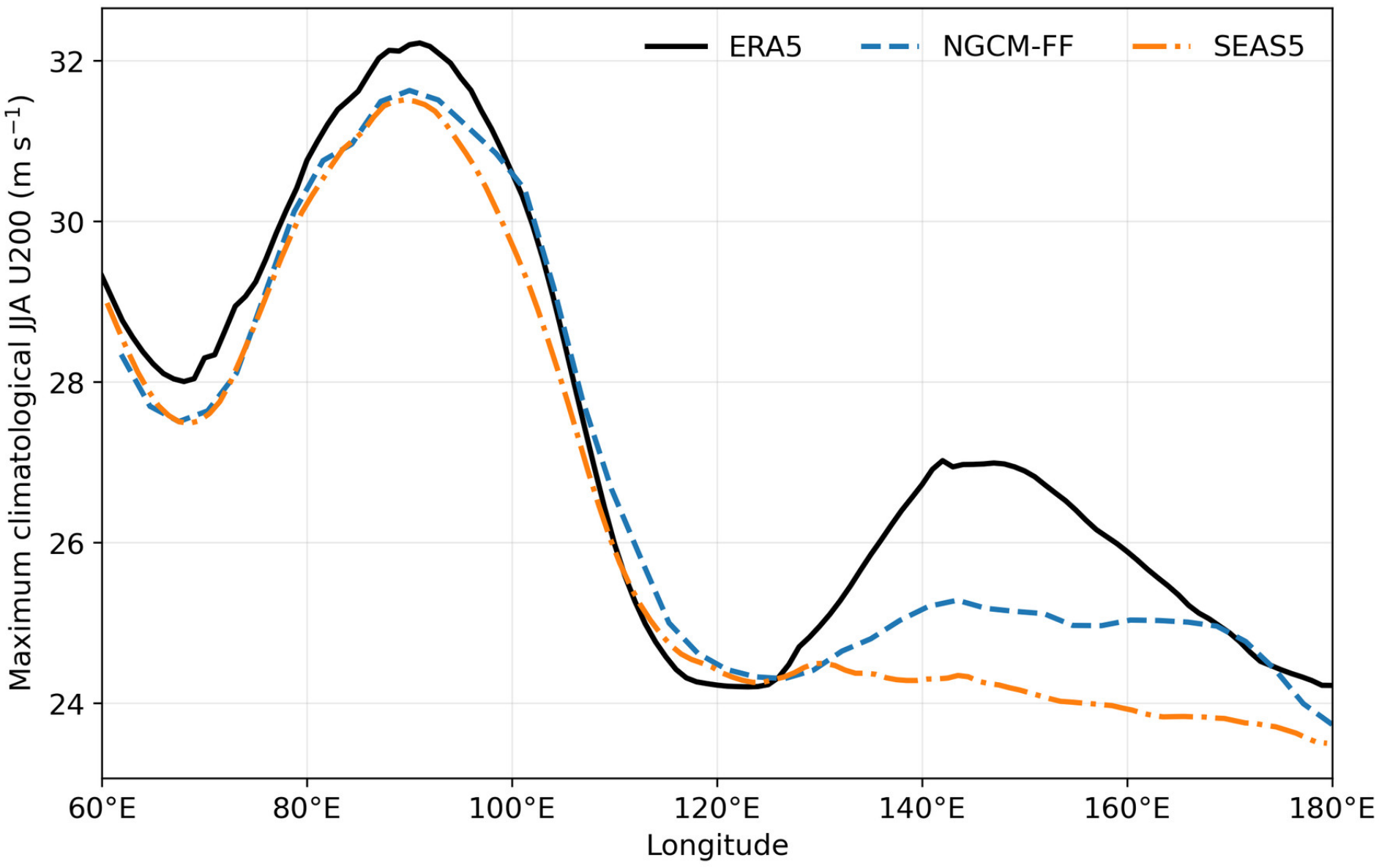

**Fig. S17. Maximum boreal summer (JJA) climatological 200-hPa zonal wind across East Asia and the western North Pacific.** Lines show ERA5 (solid black), NGCM-FF (dashed blue), SEAS5 (dash-dotted orange). At each longitude, the plotted value is the maximum climatological eastward zonal wind (m $s^{-1}$) within 10°–60°N.

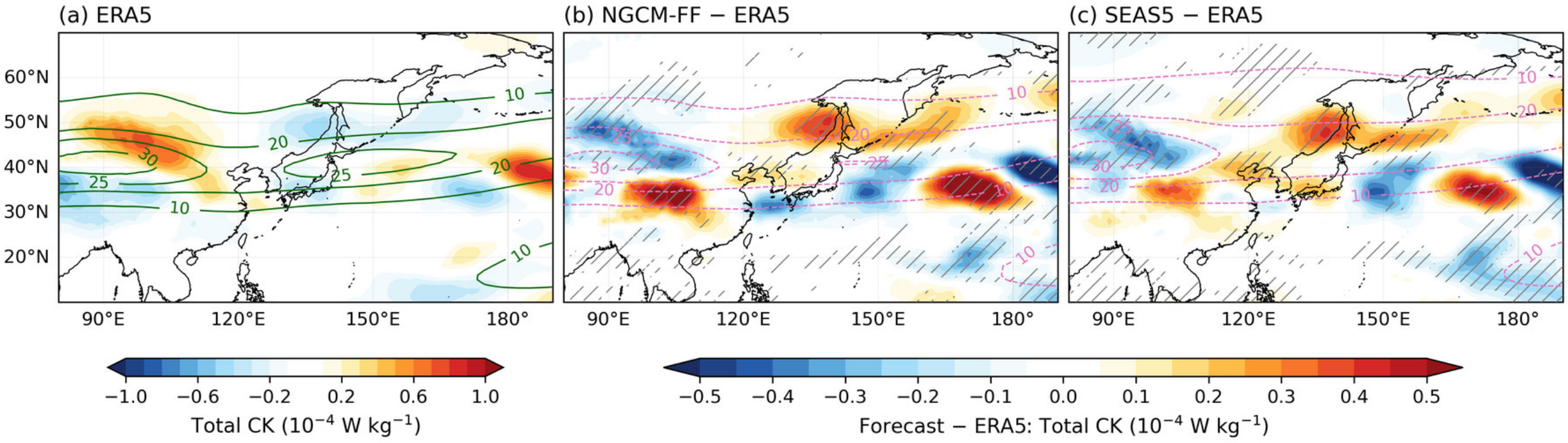

**Fig. S18. Boreal summer (JJA) mean barotropic energy conversion at 200 hPa.** Mean JJA 200-hPa barotropic energy conversion (CK; $10^{-4}$ W $kg^{-1}$) averaged during the evaluation period for **a** ERA5, **b** NGCM-FF minus ERA5, and **c** SEAS5 minus ERA5. Solid green contours show ERA5 JJA U200 climatology (10, 20, 25, and 30 m $s^{-1}$); dashed pink contours show the corresponding forecast climatology. Hatched areas denote differences significant at the 90% confidence level.

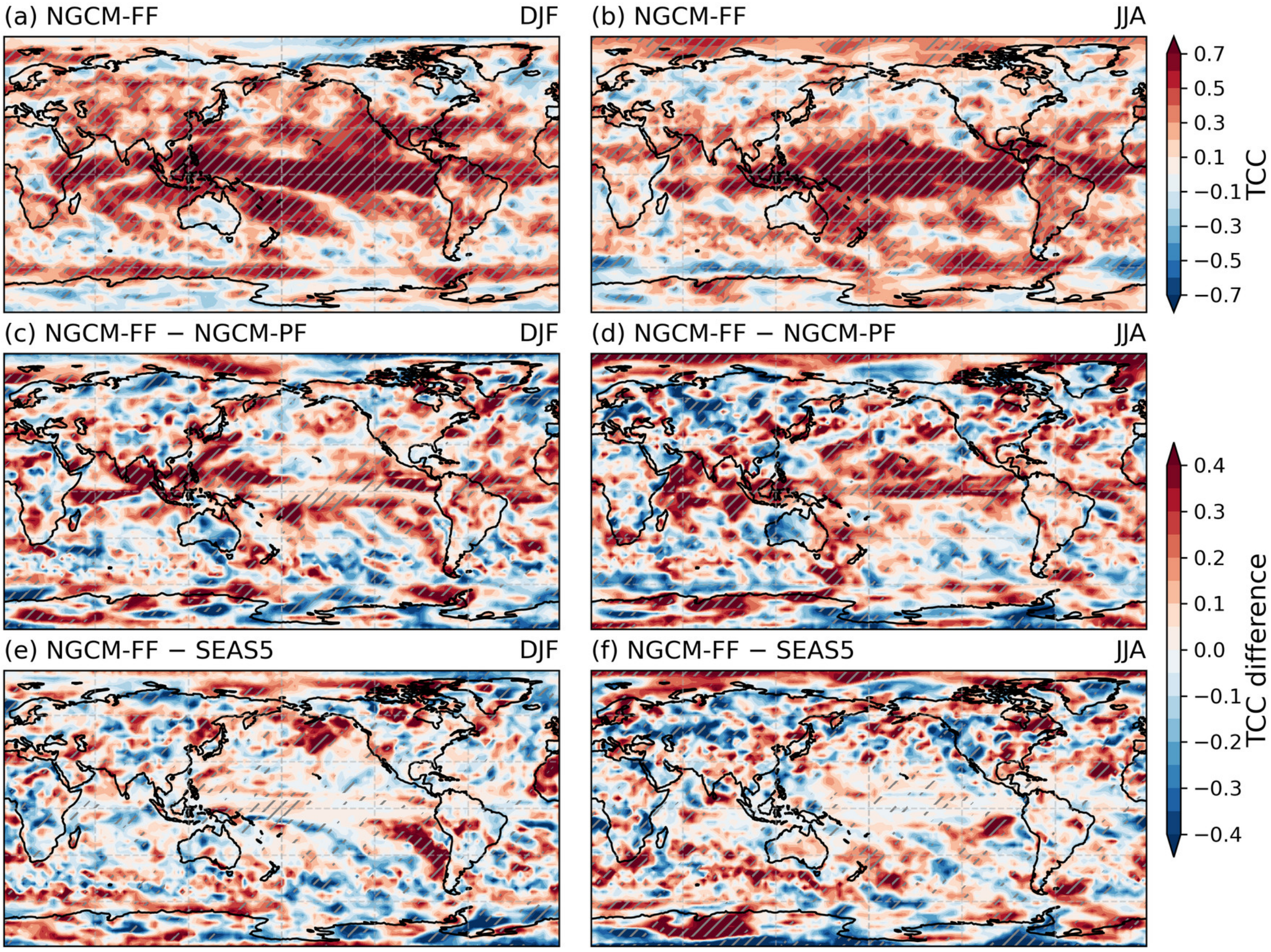

**Fig. S19. Correlation skill for precipitation anomalies during non-training periods of NeuralGCM.** **a** Temporal correlation coefficients (TCC) between the ensemble mean of predicted boreal winter (DJF) seasonal anomalies from NGCM-FF and GPCP during 1981–2024. **c, e** As in a, but for the difference in TCC between NGCM-FF and NGCM-PF, and between NGCM-FF and SEAS5, respectively. **b, d, f** As in a, c, e, but for boreal summer (JJA). Hatched areas are significant at the 90% confidence level. The period of 2001–2018 is excluded.

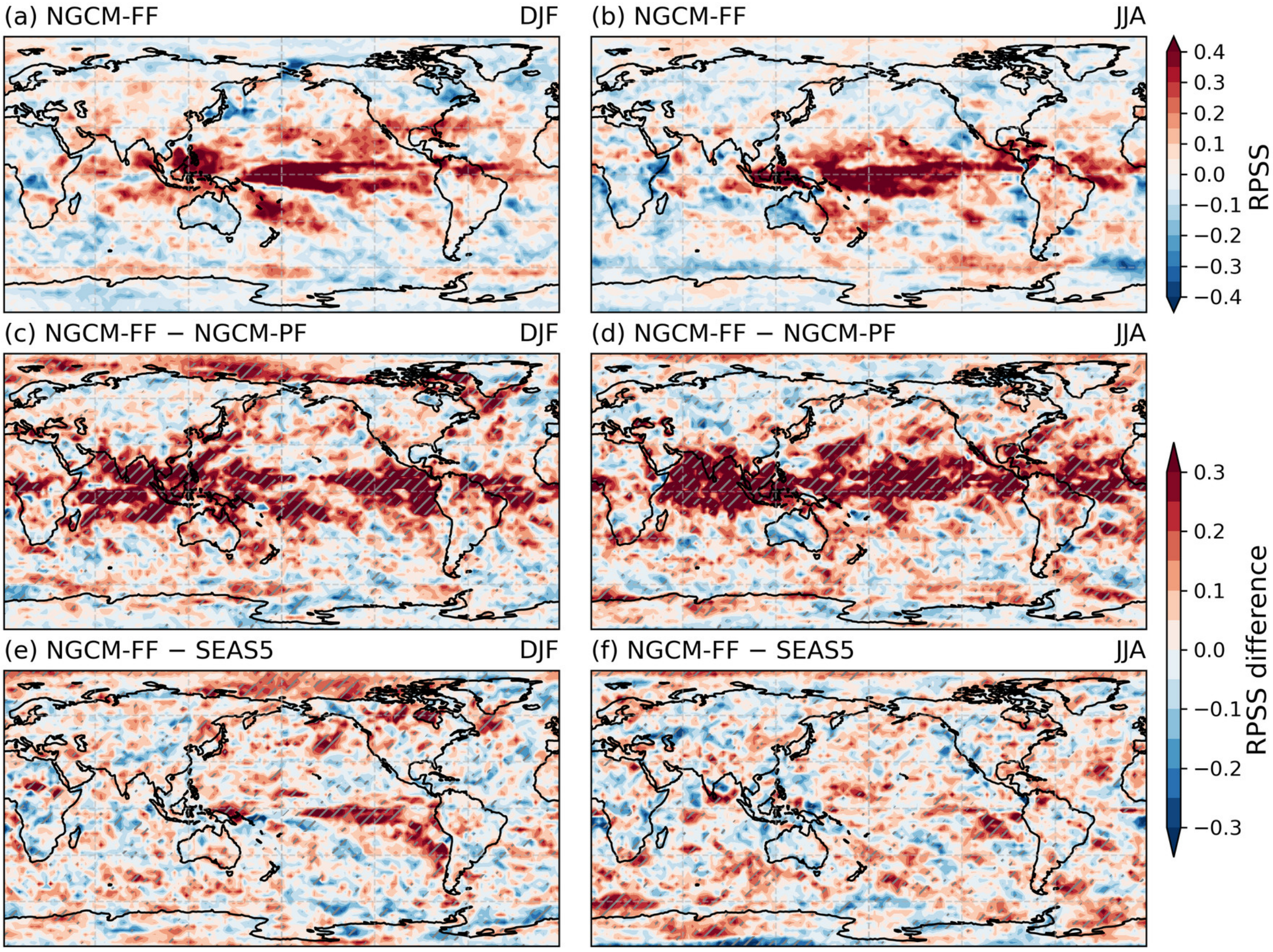

**Fig. S20. Ranked probability skill score (RPSS) for precipitation anomalies during non-training periods of NeuralGCM.** As in Fig. S4, but excluding 2001–2018.

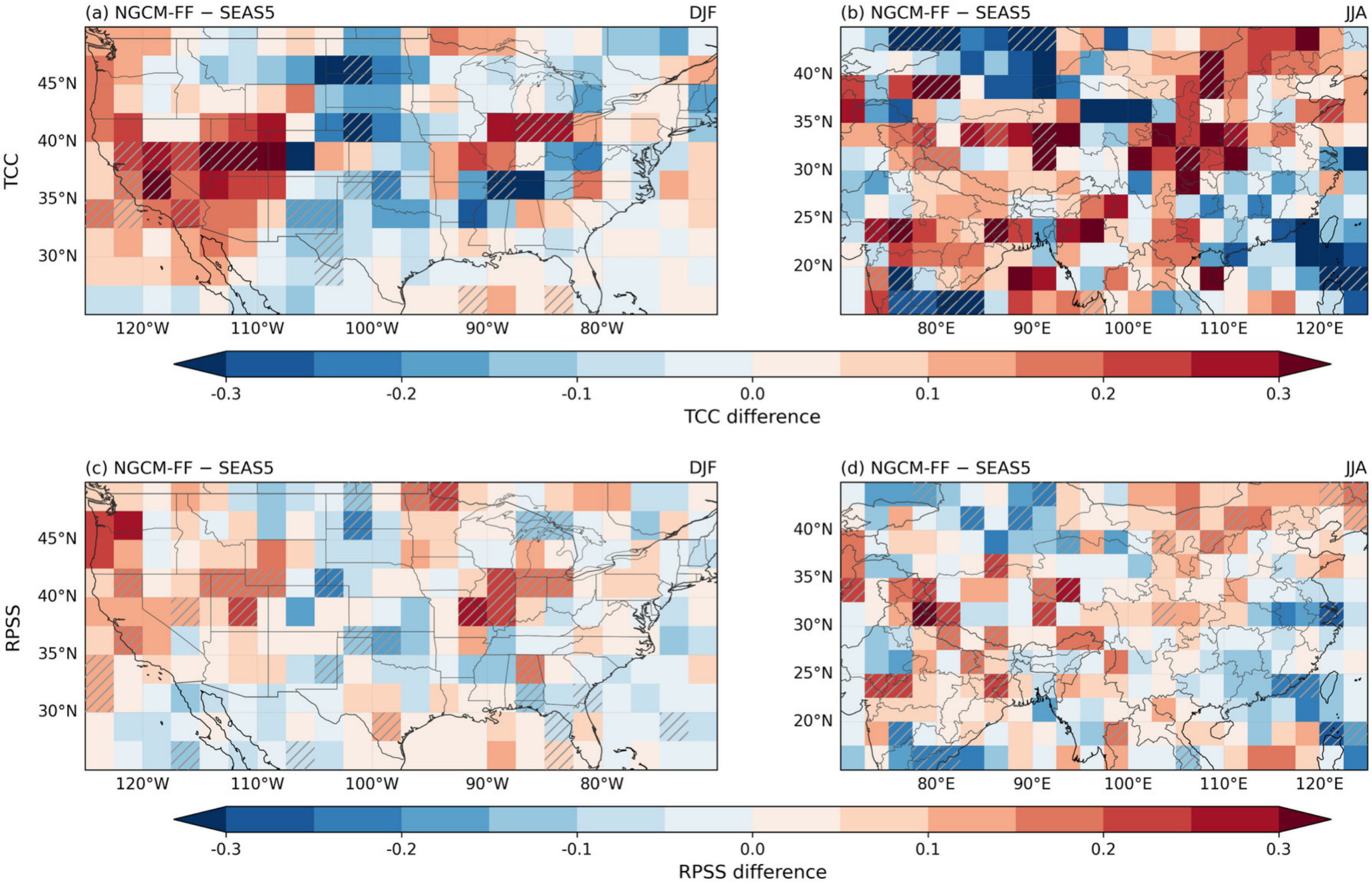

**Fig. S21. Skills for regional precipitation anomalies during non-training periods of NeuralGCM.** **a** Ensemble mean-based temporal correlation coefficient (TCC) differences in boreal winter (DJF) seasonal precipitation anomalies between NGCM-FF and SEAS5 over the United States, evaluated against GPCP. **b** As in a, but for the boreal summer (JJA) over the Tibetan Plateau and surrounding regions. **c, d** As in a, b, but for ranked probability skill score (RPSS). Hatched areas are significant at the 90% confidence level. The period of 2001–2018 is excluded.

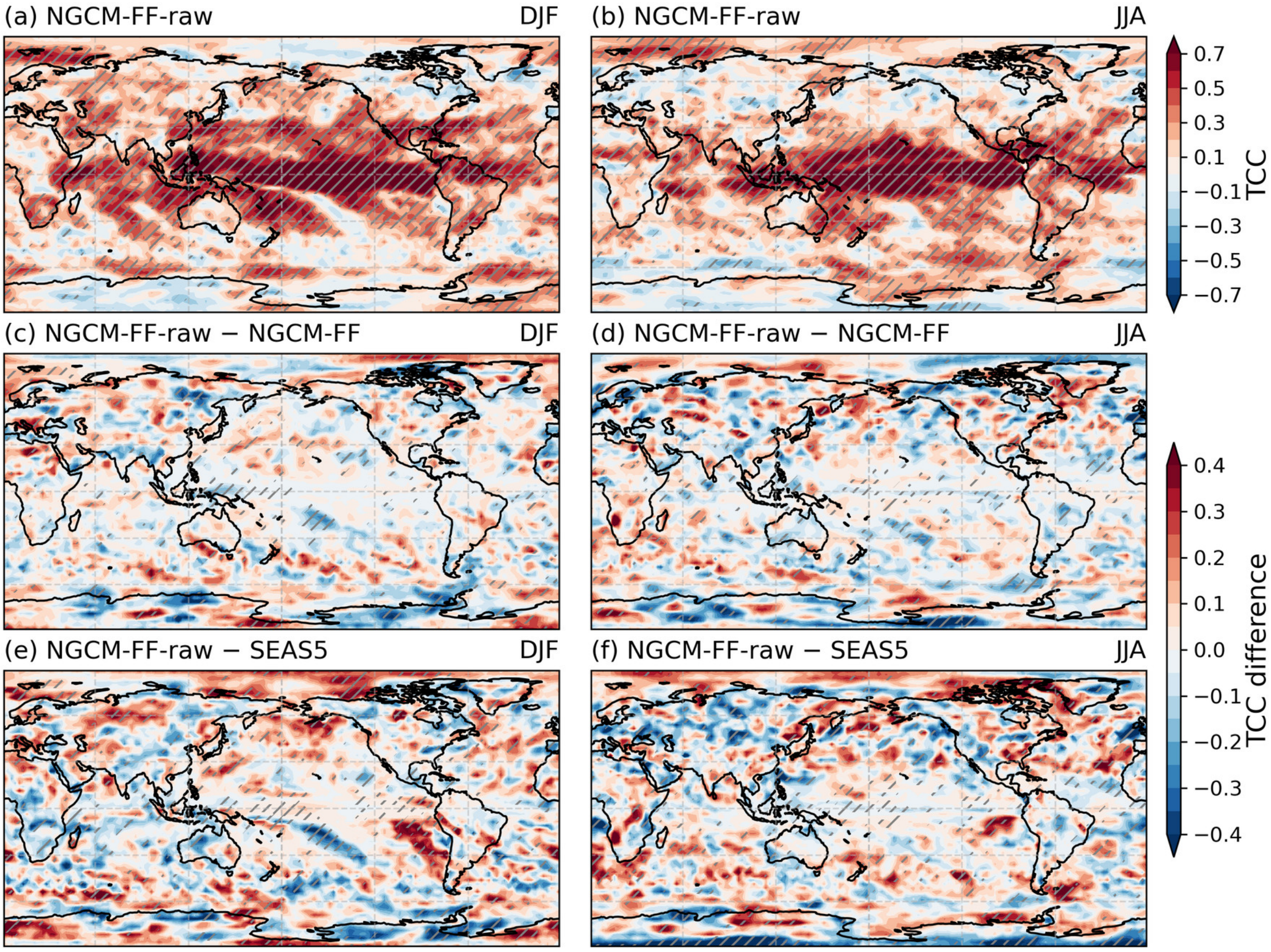

**Fig. S22. NeuralGCM’s precipitation forecast skill with raw ocean forecasts without climatology replacement.** **a** Temporal correlation coefficients (TCC) between the ensemble mean of predicted boreal winter (DJF) seasonal anomalies from NGCM-FF-raw and GPCP during 1981–2024. **c, e** As in a, but for the difference in TCC between NGCM-FF-raw and NGCM-FF, and between NGCM-FF-raw and SEAS5, respectively. **b, d, f** As in a, c, e, but for boreal summer (JJA). Hatched areas are significant at the 90% confidence level.

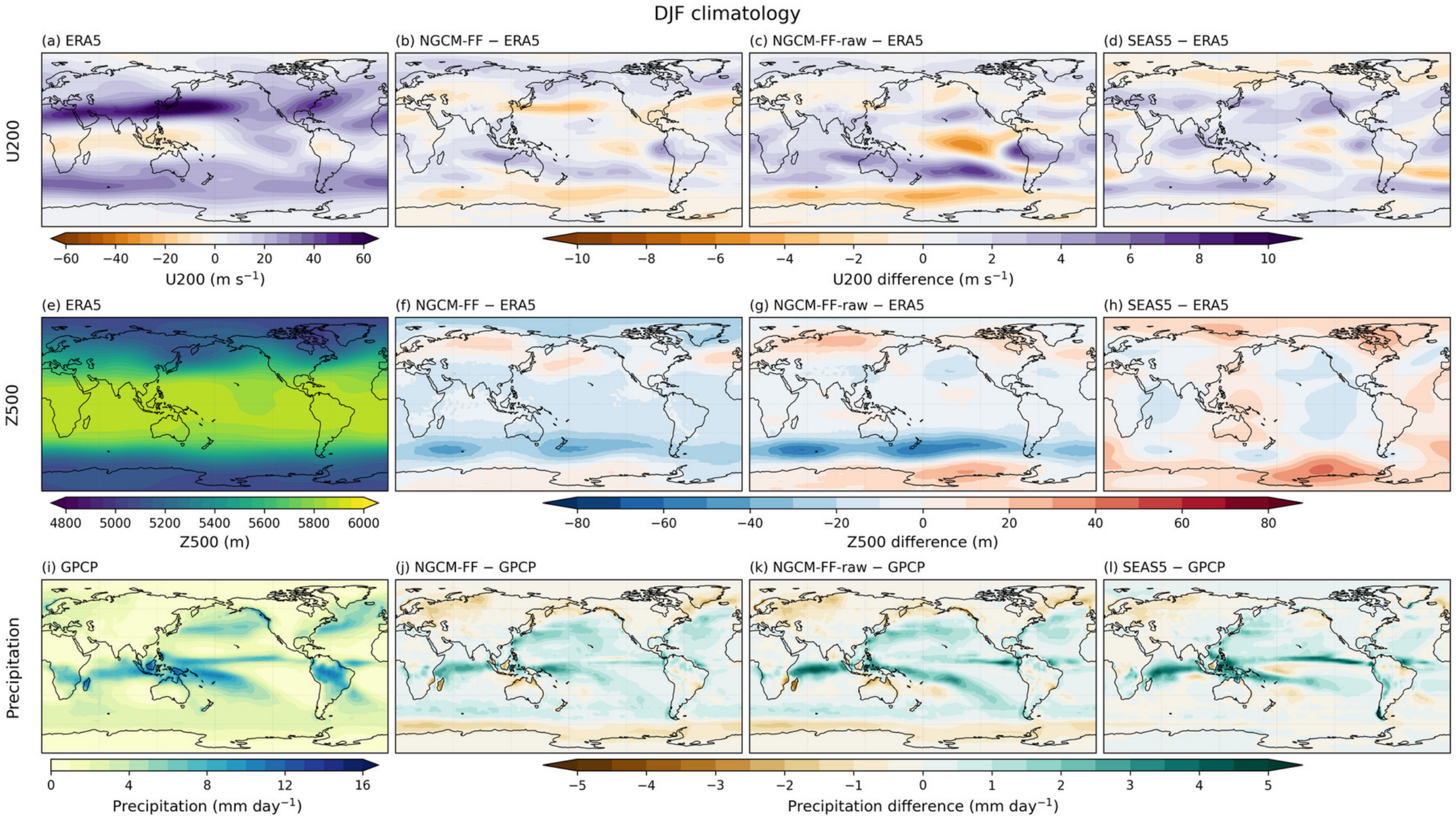

**Fig. S23. Boreal winter (DJF) global climatology and biases.** Rows show **a-d** 200-hPa zonal wind (U200; m $s^{-1}$), **e-h** 500-hPa geopotential height (Z500; m), and **i-l** precipitation (mm $day^{-1}$). The first column shows ERA5 for circulation and GPCP for precipitation. Columns 2–4 show NGCM-FF, NGCM-FF-raw, and SEAS5 minus the corresponding reference.

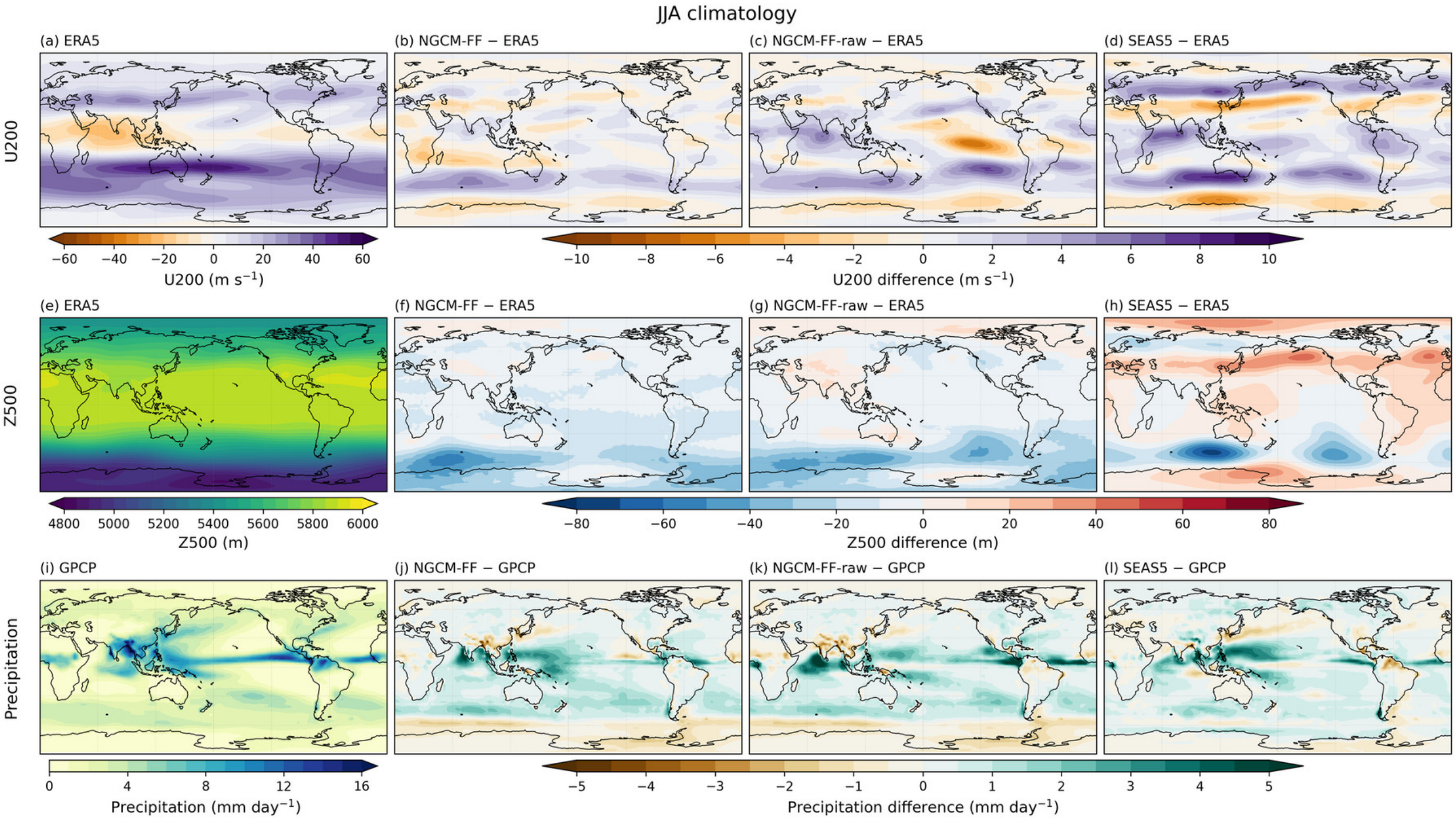

**Fig. S24. Boreal summer (JJA) global climatology and biases.** As in Fig. S23, but for JJA.

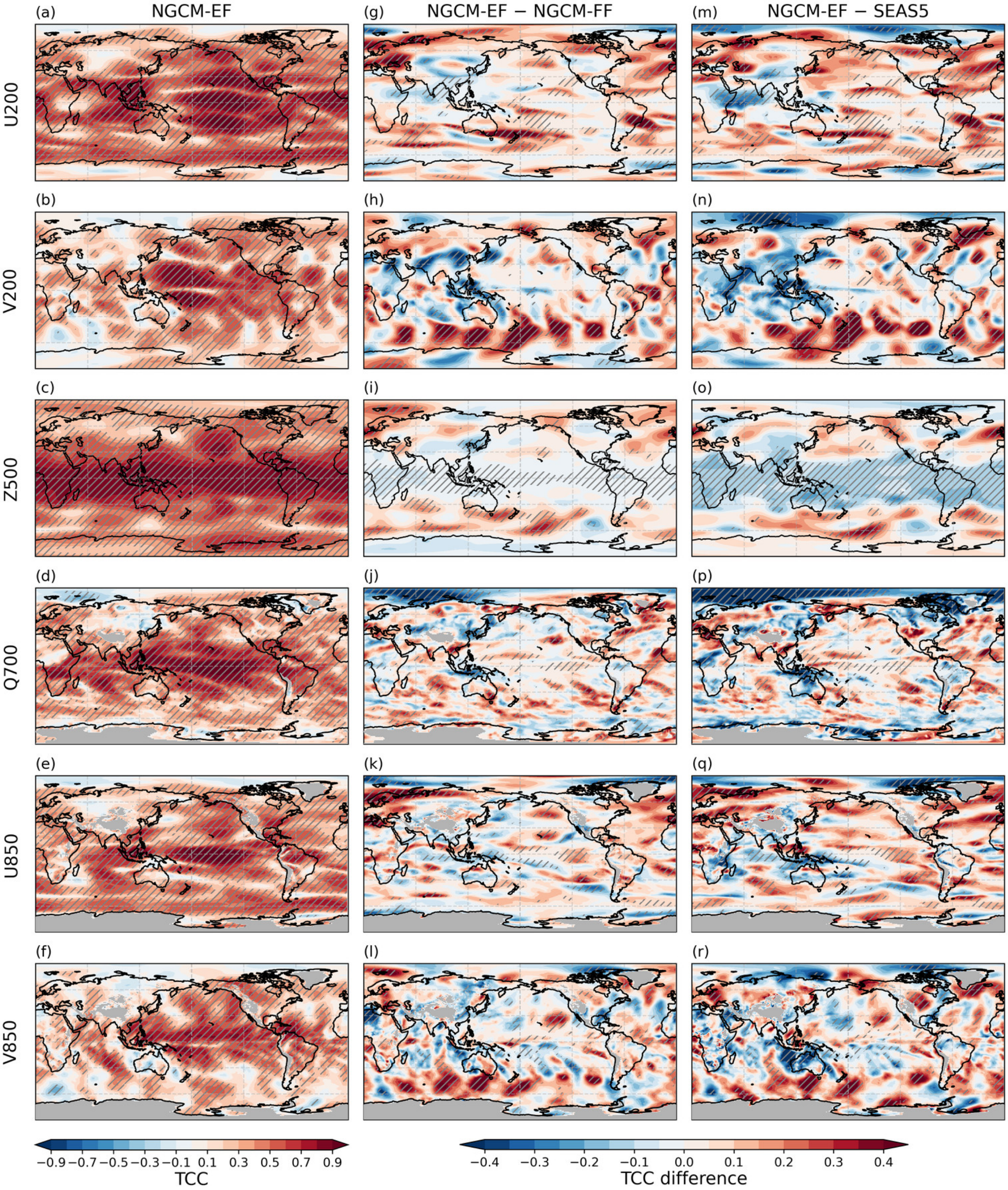

**Fig. S25. Upper bound of NeuralGCM’s circulation forecast skill in boreal winter (DJF).** Temporal correlation coefficients (TCC) between the ensemble mean of predicted DJF seasonal anomalies from NGCM-EF and ERA5 for **a** U200, **b** V200, **c** Z500, **d** Q700, **e** U850, and **f** V850 during 1981–2024. **g-l** As in a-f, but for the difference in TCC between NGCM-EF and NGCM-FF. **m-r** As in g-l, but between NGCM-EF and SEAS5. Hatched areas are significant at the 90% confidence level. Gray shading masks regions where the pressure level is below the surface.

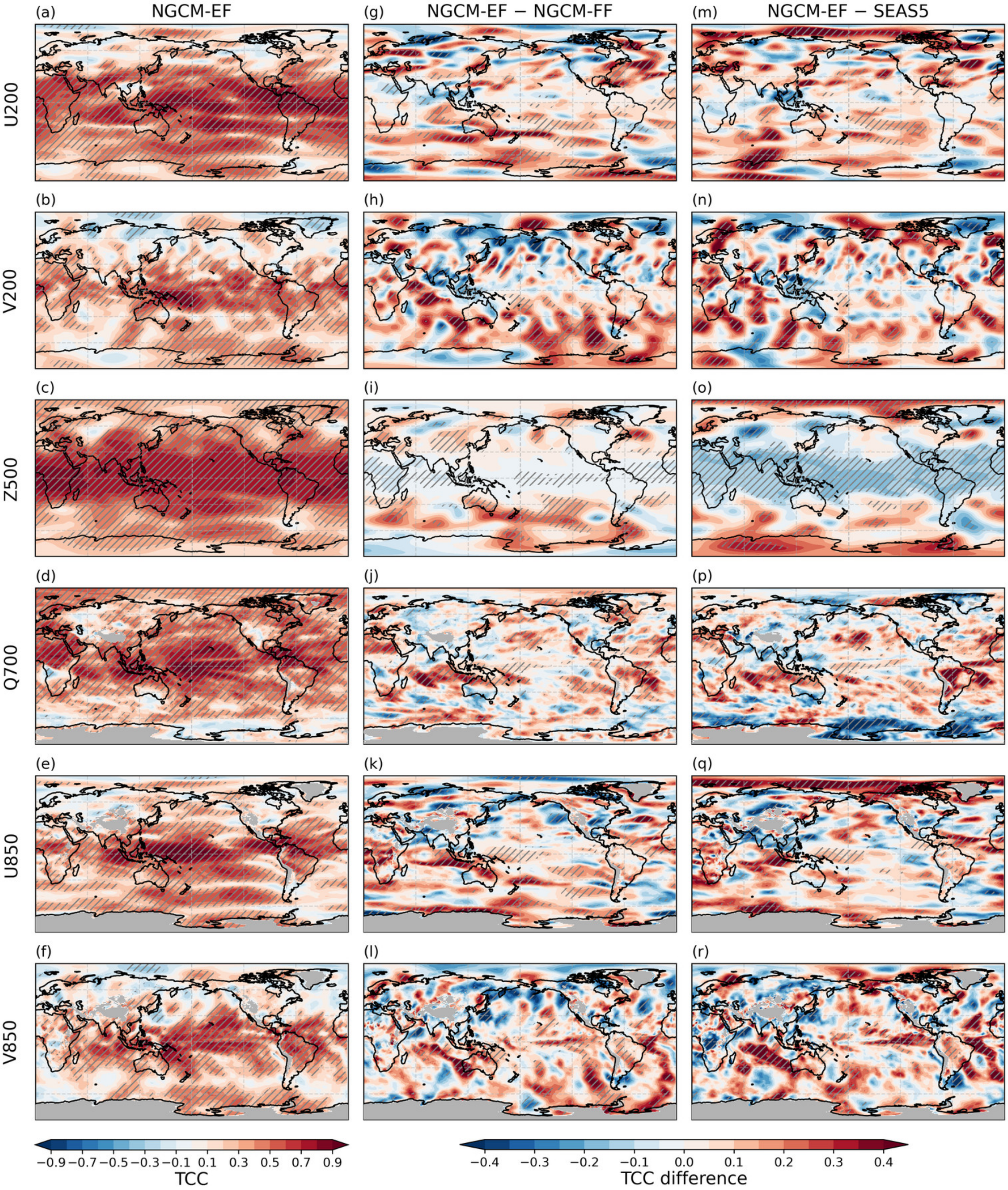

**Fig. S26. Upper bound of NeuralGCM’s circulation forecast skill in boreal summer (JJA).** As in Fig. S25, but for JJA.

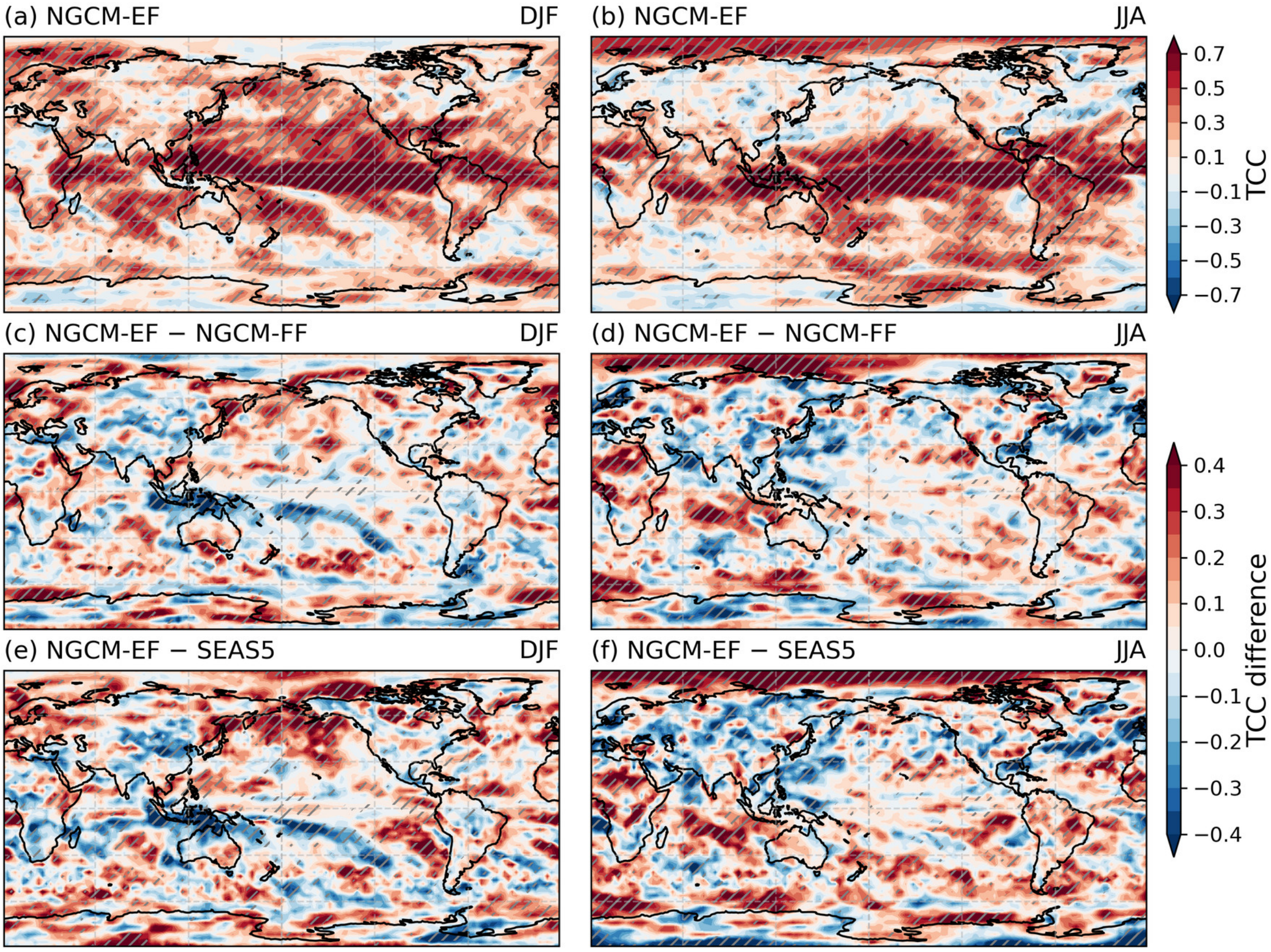

**Fig. S27. Upper bound of NeuralGCM’s precipitation forecast skill. a** Temporal correlation coefficients (TCC) between the ensemble mean of predicted boreal winter (DJF) seasonal anomalies from NGCM-EF and GPCP during 1981–2024. **c, e** As in a, but for the difference in TCC between NGCM-EF and NGCM-FF, and between NGCM-EF and SEAS5, respectively. **b, d, f** As in a, c, e, but for boreal summer (JJA). Hatched areas are significant at the 90% confidence level.